\documentclass[twocolumn]{aastex702}
\usepackage{amsmath}
\usepackage{graphicx}
\usepackage{xcolor}
\usepackage{array}

\newcommand{\gaia}{\textit{Gaia}}
\newcommand{\masyr}{\ensuremath{\mathrm{mas\,yr^{-1}}}}
\newcommand{\kms}{\ensuremath{\mathrm{km\,s^{-1}}}}

\makeatletter
\newcommand\aiuse{\@testopt\@aiuse{[}}%
\def\@aiuse[#1]#2{{\vskip6pt{\large\it AI use:} #2}}%
\makeatother

\makeatletter
\newcommand\data{\@testopt\@data{[}}%
\def\@data[#1]#2{{\vskip6pt{\large\it Data and code availability:} #2}}%
\makeatother

\newcommand{\NCand}{160}
\newcommand{\NCandPass}{8}
\newcommand{\NNullOne}{400}
\newcommand{\NNullTwo}{2,303}
\newcommand{\NNullTwoPass}{11}
\newcommand{\RateNullTwo}{0.48}
\newcommand{\RateNullTwoLo}{0.24}
\newcommand{\RateNullTwoHi}{0.85}
\newcommand{\NExpFalse}{0.8}
\newcommand{\NUnderpowered}{121}
\newcommand{\NNearer}{24}
\newcommand{\NPowered}{7}
\newcommand{\DCalMin}{10}
\newcommand{\YCalScatter}{0.3}
\newcommand{\NCalFit}{76}
\newcommand{\NRand}{300}
\newcommand{\MVdrPsaI}{-3.1}
\newcommand{\MVdrDraIII}{-3.8}
\newcommand{\MVdrPSfourtwotwo}{-2.3}
\newcommand{\MVdrPSeighteightsix}{+0.9}
\newcommand{\DPsaI}{81}
\newcommand{\rhPsaI}{54}
\newcommand{\rhLoPsaI}{11}
\newcommand{\rhHiPsaI}{13}
\newcommand{\DsearchPsaI}{89}
\newcommand{\DDraIII}{158}
\newcommand{\rhDraIII}{68}
\newcommand{\rhLoDraIII}{33}
\newcommand{\rhHiDraIII}{232}
\newcommand{\DPSeighteightsix}{10}
\newcommand{\rhPSeighteightsix}{2.3}
\newcommand{\rhLoPSeighteightsix}{0.4}
\newcommand{\rhHiPSeighteightsix}{0.5}
\newcommand{\DsearchPSeighteightsix}{9}
\newcommand{\DPSfourtwotwo}{68}
\newcommand{\rhPSfourtwotwo}{27}
\newcommand{\rhLoPSfourtwotwo}{6}
\newcommand{\rhHiPSfourtwotwo}{8}
\newcommand{\rhLoVirIV}{25}
\newcommand{\rhHiVirIV}{31}
\newcommand{\ApRhMin}{1.5}
\newcommand{\ApRhMax}{3.9}
\newcommand{\rcWone}{0.8}
\newcommand{\NPlxWone}{32}
\newcommand{\PlxWone}{0.104}
\newcommand{\PlxErrWone}{0.016}
\newcommand{\DVirIV}{58}
\newcommand{\DsearchVirIV}{71}
\newcommand{\DMVirIV}{18.80}
\newcommand{\DMVirIVLo}{18.80}
\newcommand{\DMVirIVHi}{19.00}
\newcommand{\NCandSouth}{132}
\newcommand{\NCandNorth}{28}
\newcommand{\NBrm}{12}
\newcommand{\NBall}{162}
\newcommand{\NBsurv}{149}
\newcommand{\BScreenFloor}{5.16}
\newcommand{\NExgMin}{three}
\newcommand{\NCgradeOther}{101}
\newcommand{\NNullAll}{2,703}
\newcommand{\TSouthTwo}{5.23}
\newcommand{\TNorthTwo}{5.12}
\newcommand{\AreaSouthEff}{19,394}
\newcommand{\AreaNorthEff}{4,768}
\newcommand{\NNullCoinc}{408}
\newcommand{\NNullClean}{1,895}
\newcommand{\NNullCleanPass}{7}
\newcommand{\RateNullClean}{0.37}
\newcommand{\RateNullCleanLo}{0.15}
\newcommand{\RateNullCleanHi}{0.76}
\newcommand{\NExpFalseClean}{0.6}
\newcommand{\NRejTwo}{2,468}
\newcommand{\NRejTwoPass}{13}
\newcommand{\RateRejTwo}{0.53}
\newcommand{\NKnownSys}{96}
\newcommand{\NKnownSysPass}{59}
\newcommand{\NCandApLarge}{40}
\newcommand{\NScreenSurviveWordCap}{Seven}
\newcommand{\NCandFail}{152}
\newcommand{\NCtxOutLeftWord}{Six}
\newcommand{\NCtxOutRight}{21}
\newcommand{\NCandPassDRthree}{Five}
\newcommand{\NCandPassDRthreeLower}{five}
\newcommand{\NCandPassAllWord}{eight}
\newcommand{\NKnownSysPassDRthree}{49}
\newcommand{\NMuVirIV}{20}
\newcommand{\MuDraIII}{$(+0.01\pm0.04,\,+0.30\pm0.04)$}
\newcommand{\MuLegI}{$(-3.33\pm0.04,\,+1.53\pm0.04)$}
\newcommand{\MuScrPsaI}{$(+0.55\pm0.19,\,-0.77\pm0.16)$}
\newcommand{\DraBHBSep}{1.0}
\newcommand{\DraBHBChi}{11.6}
\newcommand{\NVelSelVirIV}{ten}
\newcommand{\NVelMemVirIV}{seven}
\newcommand{\VelMemLoVirIV}{+148}
\newcommand{\VelMemHiVirIV}{+174}
\newcommand{\NVelOtherVirIV}{three}
\newcommand{\VelOtherLoVirIV}{+63}
\newcommand{\VelOtherHiVirIV}{+89}
\newcommand{\TieSimLo}{30}
\newcommand{\TieSimHi}{69}
\newcommand{\NTieRows}{five}
\newcommand{\TestInputs}{71\,kpc and $10.5'$, 158\,kpc and $3.0'$, 89\,kpc and $6.5'$, 71\,kpc and $3.0'$, 9\,kpc and $3.0'$, 251\,kpc and $6.7'$, 355\,kpc and $4.5'$, and 63\,kpc and $3.0'$}
\newcommand{\YCalA}{{-}2.80}
\newcommand{\YCalB}{0.41}
\newcommand{\ChaSpecStar}{0.76}
\newcommand{\ChaHBG}{20.5}
\newcommand{\CalAboveN}{43}
\newcommand{\CalAbovePass}{31}
\newcommand{\CalBelowN}{33}
\newcommand{\CalBelowPass}{14}
\newcommand{\NSelVirIV}{68}
\newcommand{\NSelMedVirIV}{37}
\newcommand{\NGrpVirIV}{48}
\newcommand{\ClqVirIV}{20}
\newcommand{\ClqMedVirIV}{15}
\newcommand{\ClqGeVirIV}{32}
\newcommand{\JChiVirIV}{1134}
\newcommand{\JDofVirIV}{94}
\newcommand{\RedrawVirIV}{99.0}
\newcommand{\ClqDraIII}{7}
\newcommand{\ClqMedDraIII}{1}
\newcommand{\ClqGeDraIII}{0}
\newcommand{\JChiDraIII}{17}
\newcommand{\JDofDraIII}{14}
\newcommand{\RedrawDraIII}{99.7}
\newcommand{\ClqPsaI}{6}
\newcommand{\ClqMedPsaI}{3}
\newcommand{\ClqGePsaI}{2}
\newcommand{\ClqScrPsaI}{5}
\newcommand{\ClqGeScrPsaI}{3}
\newcommand{\JChiPsaI}{45}
\newcommand{\JDofPsaI}{20}
\newcommand{\RedrawPsaI}{100}
\newcommand{\ClqChaIV}{6}
\newcommand{\ClqMedChaIV}{2}
\newcommand{\ClqGeChaIV}{0}
\newcommand{\JChiChaIV}{17}
\newcommand{\JDofChaIV}{14}
\newcommand{\RedrawChaIV}{62}
\newcommand{\ClqLegI}{46}
\newcommand{\ClqMedLegI}{10}
\newcommand{\ClqGeLegI}{0}
\newcommand{\JChiLegI}{319}
\newcommand{\JDofLegI}{130}
\newcommand{\RedrawLegI}{$>$99.9}
\newcommand{\RedrawGrpFracChaIV}{0.73}
\newcommand{\RedrawGrpExpChaIV}{2.2}
\newcommand{\RedrawScrChaIV}{64}
\newcommand{\RedrawNGC}{100}
\newcommand{\RedrawQSO}{95}
\newcommand{\RedrawICA}{86}
\newcommand{\NamePSeighteightsix}{LSDR11 J1042$-$4226 / Legacy~1}
\newcommand{\NamePSfourtwotwo}{LSDR11 J1206$-$8059 / Chamaeleon~IV}
\newcommand{\NamePsaI}{LSDR11 J2157$-$3242 / Piscis Austrinus~I}
\newcommand{\NameDraIII}{LSDR11 J1841+7540 / Draco~III}
\newcommand{\MVadoptPsaI}{-3.1}
\newcommand{\NRejSmall}{1,040}
\newcommand{\NRejSmallPass}{4}
\newcommand{\NRejLarge}{1,428}
\newcommand{\NRejLargePass}{9}
\newcommand{\NKnownBright}{51}
\newcommand{\NKnownBrightPass}{39}
\newcommand{\NKnownFaint}{32}
\newcommand{\NRejRealPass}{twelve}
\newcommand{\NCandPassWord}{Eight}
\newcommand{\NullFloorTS}{4.6}
\newcommand{\NullMedTS}{4.83}
\newcommand{\CandMedTS}{5.53}
\newcommand{\NNullUnexpl}{six}
\newcommand{\NRejLtSeven}{1,788}
\newcommand{\NRejLtSevenPass}{two}
\newcommand{\RateRejLtSeven}{0.11}
\newcommand{\NCandLtSeven}{134}
\newcommand{\NCandLtSevenPass}{four}
\newcommand{\ExpMatched}{0.4}
\newcommand{\PctRejMinAp}{45}
\newcommand{\PctCandMinAp}{80}
\newcommand{\NRejLateB}{six}
\newcommand{\NRejLateBTargets}{five}
\newcommand{\NRejLtSevenK}{2}
\newcommand{\NCandLtSevenK}{4}
\newcommand{\NBexcl}{13}
\newcommand{\NSearchEntries}{2,782}
\newcommand{\RateRandLo}{0.1}
\newcommand{\RateRandHi}{0.2}
\newcommand{\ExpRandLo}{0.2}
\newcommand{\ExpRandHi}{0.3}
\newcommand{\RateRandSmLo}{0.08}
\newcommand{\RateRandSmHi}{0.14}
\newcommand{\RateRandLgLo}{0.14}
\newcommand{\RateRandLgHi}{0.23}
\newcommand{\GmedNewLo}{20.4}
\newcommand{\GmedNewHi}{20.5}
\newcommand{\ChaEBV}{0.30}
\newcommand{\ChaLat}{-18}
\newcommand{\NCalElig}{80}
\newcommand{\NCandPrelim}{167}
\newcommand{\PdMedian}{17}
\newcommand{\PdAboveLo}{14}
\newcommand{\PdAboveHi}{87}
\newcommand{\PdDwarfLo}{37}
\newcommand{\PdDwarfHi}{47}
\newcommand{\PdVirIV}{4}
\newcommand{\PdCalExp}{46}
\newcommand{\PdCalObs}{50}
\newcommand{\CompFracMax}{14}
\newcommand{\CompFracN}{three}
\newcommand{\CompFracCandMax}{8}
\newcommand{\ChaHoleAllow}{0.09}
\newcommand{\ChaHolePct}{38}
\newcommand{\ChaHoleScat}{0.06}
\newcommand{\ChaHoleE}{{-}0.02}
\newcommand{\ChaHoleErr}{0.01}
\newcommand{\ChaNMdwarf}{50}
\newcommand{\ChaBoxN}{41}
\newcommand{\ChaNCompDust}{354}
\newcommand{\ChaHoleCorr}{0.5}
\newcommand{\ChaNCompM}{338}
\newcommand{\NFar}{63}
\newcommand{\NNear}{58}
\newcommand{\PdVirIVBest}{72}
\newcommand{\ZNearCand}{0.68}
\newcommand{\ZNearCandErr}{0.13}
\newcommand{\ZNearField}{0.39}
\newcommand{\ZNearFieldErr}{0.03}
\newcommand{\ZNearRej}{0.14}
\newcommand{\ZNearRejErr}{0.02}
\newcommand{\NEmpHigher}{86}
\newcommand{\NEmpLower}{19}
\newcommand{\NUnderCMall}{123}
\newcommand{\NUnderBootLoTwo}{104}
\newcommand{\NUnderBootHiTwo}{124}
\newcommand{\NCalDropped}{four}
\newcommand{\ExpMatchedLo}{0.3}
\newcommand{\ExpMatchedHi}{0.9}
\newcommand{\MatchedBinEdges}{5.16, 5.5, 6, 7, 10}
\newcommand{\MatchedBinRej}{0/678, 2/631, 0/479, 1/374, and 10/279}
\newcommand{\MatchedBinCand}{74, 36, 24, 20, and 6}
\newcommand{\NPoweredOther}{five}
\newcommand{\NPoweredNoExcess}{two}
\newcommand{\ApPassMaxVirIV}{11}
\newcommand{\ApPassMaxDraIII}{6}
\newcommand{\ApPassMaxPsaI}{8}
\newcommand{\ApPassMaxPSfourtwotwo}{3}
\newcommand{\ApPassMaxPSeighteightsix}{4}
\newcommand{\NDwarfPredBelow}{four}
\graphicspath{{figures/}}   %

\shorttitle{Satellite Candidates with \gaia\ DR4 Motions}
\shortauthors{R. H. Wechsler}

\begin{document}

\title{
Testing Milky Way Satellite Candidates Identified in Legacy Surveys Imaging with \gaia\ DR4 Proper Motions
}

\author[0000-0003-2229-011X]{Risa H. Wechsler}
\affiliation{Kavli Institute for Particle Astrophysics and Cosmology, Stanford University, Stanford, CA 94305, USA}
\affiliation{Department of Physics, Stanford University, Stanford, CA 94305, USA}
\affiliation{SLAC National Accelerator Laboratory, Menlo Park, CA 94025, USA}
\email{rwechsler@stanford.edu}

\begin{abstract}
Faint stellar concentrations in imaging surveys can be Milky Way satellites, chance alignments, or unrelated stellar populations.
We use \gaia\ DR4 astrometry to test \NCand\ satellite candidates identified in DESI Legacy Imaging Surveys DR11.
Around each candidate we count \gaia\ sources with parallaxes and proper motions compatible with its distance and identify the largest group sharing a proper motion.
A candidate passes if, for each count, at most two of \NRand\ nearby apertures match or exceed its count. \NCandPassWord\ of the \NCand\ candidates (5\%) pass, compared with approximately 0.5\% of both held-out imaging peaks and rejected search entries, and  \NKnownSysPass\ of \NKnownSys\ known satellites and star clusters recovered by the search.
Three detections trace background quasars, sources likely associated with NGC~1395, and a young Magellanic Bridge association.
Our search identified Virgo~IV, spectroscopically confirmed in a companion Letter, and independently recovered Draco~III, reported by UNIONS.
The three new candidates are a dwarf-galaxy candidate at \DPsaI\,kpc ($M_V=\MVdrPsaI$, $r_h=\rhPsaI$\,pc) whose co-moving group includes three blue horizontal-branch candidates, a marginal dwarf-galaxy candidate at \DPSfourtwotwo\,kpc ($M_V=\MVdrPSfourtwotwo$, $r_h=\rhPSfourtwotwo$\,pc), and a faint star cluster candidate at 10--14\,kpc ($M_V=\MVdrPSeighteightsix$, $r_h=\rhPSeighteightsix$\,pc).
\NCandPassDRthree\ of the eight pass in DR3, but both new dwarf-galaxy candidates pass only in DR4.
Beyond 30\,kpc, 63 candidates with predicted excesses below threshold failed the count test.
Their \gaia\ counts favor a satellite fraction below half, conditional on the adopted background and luminosity calibrations.
\end{abstract}


\section{Introduction}\label{sec:intro}
Wide-area imaging surveys identify faint Milky Way satellites as concentrations of resolved stars whose colors and magnitudes are consistent with a common distance \citep[e.g.,][]{willman2005,belokurov2007,bechtol2015,koposov2015,drlicawagner2020,tan2026census}.
Near the detection limit, it can be difficult to distinguish ultra-faint galaxies and star clusters from chance alignments, globular clusters around background galaxies, and young stellar populations in the Magellanic periphery.

The abundance and properties of Milky Way dwarf galaxies provide important tests of dark matter models on small scales \citep[e.g.,][]{simon2019,nadler2020}.
Establishing which candidates are dwarf galaxies generally requires spectroscopy on large telescopes.
We can use the fact that stars in a satellite share a common distance and systemic motion to identify the most promising targets for spectroscopy.

Earlier studies used photometry, sky positions, and \gaia\ proper motions to identify likely members and estimate the systemic motions of confirmed and candidate satellites \citep[e.g.,][]{pace2019,mcconnachie2020,battaglia2022,pace2022,delpino2026}, and \citet{torrealba2019} and \citet{darraghford2021} searched for satellites using sky positions and proper motions together.
With \gaia\ DR4, we can test for common motion among stars as faint as $G\approx20$--21 \citep{gaiamission,gaiadr4summary,hernandez2026,fabricius2026}.

Here we investigate \NCand\ candidate satellite systems, selected for follow-up from our search (R. H. Wechsler, in preparation; hereafter the search paper) of DR11 imaging from the DESI Legacy Imaging Surveys \citep{dey2019}.\footnote{\url{https://www.legacysurvey.org/dr11/description/}}
For each candidate we ask whether it contains both an excess of \gaia\ sources and a group sharing a proper motion. We calibrate this test with nearby comparison apertures, known systems, and imaging peaks away from known systems. A shared motion corroborates a population of stars, but satellites are not the only populations that can pass.

\section{The Imaging Candidates}\label{sec:cands}
\paragraph{Search and footprint} The search paper applied a matched filter to DR11 $g,r$ point sources over a grid of distances \citep{bechtol2015,drlicawagner2020}. Each resulting peak has a detection significance, $\sqrt{\mathrm{TS}}$, where TS is the likelihood-ratio test statistic, and a best-fitting distance, which we call the search distance. DR11 combines DECam imaging with imaging of the northern sky from the Beijing--Arizona Sky Survey (BASS) and the Mayall $z$-band Legacy Survey (MzLS). We use DECam wherever DR11 has DECam depth, which in the northern Galactic cap extends to $\delta\approx32^\circ$, and BASS/MzLS on the remaining sky. We call these two regions south and north. After masking and weighting by the unmasked fraction, their effective areas are \AreaSouthEff\ and \AreaNorthEff\,deg$^2$. The thresholds used for follow-up ($\sqrt{\mathrm{TS}}=\TSouthTwo$ south, \TNorthTwo\ north) yield one peak per 20\,deg$^2$ of effective area in sky with no known satellite. We call the \NSearchEntries\ peaks above these thresholds search entries.

\paragraph{Prioritizing peaks} We built a set of diagnostic tests for each peak not matched to a known system. This includes a isochrone-filtered stellar-density map, a radial profile, and color--magnitude diagrams of the peak and its surrounding field. Automated readers examined this set of tests in two rounds. Each reader was an instance of a language model working from a fixed rubric (see the search paper). The first sorted peaks into likely stellar systems, possible systems, or neither. The second, with names and positions hidden, graded the likely and possible systems A, B, or C. Grade A required a converged profile fit and at least two evolutionary stages traced by candidate members, such as the red-giant and horizontal branches, with no comparable features in the surrounding field. Grade B indicated partial or sparse evidence. We checked both rounds with known dwarfs hidden among the peaks.

\begin{table*}
\caption{Definition of the \gaia\ DR4 proper-motion test (left), and the samples it was applied to (right)\label{tab:method}}
\footnotesize\setlength{\tabcolsep}{4pt}
\noindent\begin{minipage}[t]{0.485\textwidth}
\begin{tabular}[t]{@{}>{\raggedright\arraybackslash}p{2.3cm}>{\raggedright\arraybackslash}p{5.1cm}@{}}
\hline\hline
Quantity & Definition \\
\hline
Position, distance & DR11 peak position and search distance~$D$ \\
Aperture & Radius $2r_h$, limited to $3'$--$12'$, where $r_h$ is the half-light radius of a circular Plummer fit to the DR11 profile (1) \\
Sources & $G<21$; five- or six-parameter astrometric solution; renormalized unit weight error (RUWE) $<1.4$ (2); no unreliable-astrometry flag (3) \\
Parallax cut & $\varpi-1/D<3\sigma_\varpi$ (one-sided) \\
Motion cut & Within 400\,\kms\ at $D$ of the solar reflex motion, plus $3\sigma_\mu$ \\
$N_{\rm sel}$ & Sources in the aperture passing the cuts above \\
$N_{\rm grp}$ & Largest number of those sources whose motions agree with one of them ($\chi^2<4.61$), that one included \\
Comparison apertures & \NRand, same radius and cuts, centers drawn uniformly over the annulus $0\fdg25$--$0\fdg75$ from the position \\
Pass & For each count, at most two comparison apertures match or exceed the candidate ($p<0.01$) \\
\hline
\multicolumn{2}{@{}p{7.6cm}@{}}{\rule{0pt}{2.8ex}\textbf{References}---(1) \citet{plummer1911}; (2) \citet{lindegren2021}; (3) \citet{hernandez2026}.} \\
\end{tabular}
\end{minipage}\hfill
\begin{minipage}[t]{0.485\textwidth}
\begin{tabular}[t]{@{}>{\raggedright\arraybackslash}p{3.0cm}>{\raggedright\arraybackslash}p{1.9cm}l@{}}
\hline\hline
Sample & Role & Passed / Tested \\
\hline
Known systems & development & \NKnownSysPass/\NKnownSys \\
Field peaks & development & 0/\NNullOne \\
Field peaks, held out & validation & \NNullTwoPass/\NNullTwo\ (\RateNullTwo\%) \\
\quad not search entries & post hoc subset & \NNullCleanPass/\NNullClean\ (\RateNullClean\%) \\
Rejected entries & comparison & \NRejTwoPass/\NRejTwo\ (\RateRejTwo\%) \\
\quad $\BScreenFloor\leq\sqrt{\mathrm{TS}}<7$ & subset & \NRejLtSevenK/\NRejLtSeven\ (\RateRejLtSeven\%) \\
Candidates (final sample) & result & \NCandPass/\NCand \\
\quad $\BScreenFloor\leq\sqrt{\mathrm{TS}}<7$ & subset & \NCandLtSevenK/\NCandLtSeven \\
\hline
\multicolumn{3}{@{}p{7.7cm}@{}}{\rule{0pt}{2.8ex}\textsc{Note}---The motion cut keeps a source if $|\boldsymbol{\mu}-\boldsymbol{\mu}_{\rm reflex}|<400\,\kms/(4.74\,D)+3\sigma_\mu$, with $D$ in kpc, proper motions in \masyr, and $\sigma_\mu^2=\sigma_{\mu_{\alpha*}}^2+\sigma_{\mu_\delta}^2$. Two sources $i$ and $j$ agree if $\chi^2=\Delta\boldsymbol{\mu}^{\rm T}(\mathsf{C}_i+\mathsf{C}_j+2s^2\mathsf{I})^{-1}\Delta\boldsymbol{\mu}<4.61$, where $\Delta\boldsymbol{\mu}$ is the difference of their proper motions, $\mathsf{C}$ is each source's $2\times2$ proper-motion covariance including the \gaia\ correlation coefficient, and $s=10\,\kms/(4.74\,D)$; 4.61 is the 90\% level for two components. $p=(1+n_{\geq})/301$, where $n_{\geq}$ is the number of comparison apertures that match or exceed the candidate. Positions without a measured size, including all field peaks, use the $3'$ minimum aperture. Indented rows are subsets of the row above them; Appendix~\ref{app:controls} describes the samples.
} \\
\end{tabular}
\end{minipage}
\vspace{6pt}
\end{table*}

\paragraph{From grades to candidates} The second round gave 25 peaks grade A. Eleven proved to be cataloged systems. We checked the other 14 individually against \gaia\ DR3 classifications and astrometry \citep{gaiadr3}, WISE colors \citep{wright2010}, public spectra from SDSS \citep{sdssdr17} and DESI~DR1 \citep{desidr1}, and galaxy-cluster catalogs \citep{wen2012,rykoff2014,zou2021,wen2024}. Ten survived; most of the other four were consistent with foreground stars superposed on extragalactic sources. We used DR3 astrometry primarily to exclude foreground stars and quasars. Two of the ten candidates showed a DR3 proper-motion group. For the star cluster candidate, we identified the group only after selecting the candidate. The other fails the DR4 test. Neither new dwarf-galaxy candidate showed a significant DR3 group.

We screened the \NBall\ grade-B peaks automatically and excluded \NBexcl. One lies in the main body of Sagittarius. In the other \NBrm, DESI DR1 \citep{desidr1} or \gaia\ DR4 identified at least \NExgMin\ of the stars defining the peak as quasars or galaxies, and without those sources the estimated significance of the peak falls below that of the least significant candidate on the list ($\sqrt{\mathrm{TS}}=\BScreenFloor$). None of the \NBexcl\ excluded peaks passes the test of Section~\ref{sec:test}. The remaining \NBsurv\ are candidates.

We also included one grade-C peak, now identified as Virgo~IV, because of its DR11 radial profile, a common motion in \gaia\ DR3, and a cold DESI DR1 velocity group distinct from Sagittarius. Its DR4 pass is therefore not independent of its selection. Of the other \NCgradeOther\ grade-C peaks, none meets the co-moving group requirement in DR3 (Appendix~\ref{sec:dr3}) or passes both requirements in DR4.

The \NCand\ candidates are thus ten grade-A peaks, \NBsurv\ grade-B peaks, and Virgo~IV. Of these, \NCandSouth\ lie in the south and \NCandNorth\ in the north. The list includes four independent imaging recoveries of systems published after our search's reference catalog of known systems was assembled: Draco~III, UNIONS~2, and UNIONS~3 from the Ultraviolet Near Infrared Optical Northern Survey \citep[UNIONS;][]{smith2026}, and DELVE~8 \citep{overdeck2026}.

We call the other search entries rejected entries: those that are neither candidates, known systems, nor the \NBexcl\ grade-B peaks excluded above. Rejected entries failed the search's automated triage or the review, were not reviewed, or were matched to cataloged clusters only later.

\section{The Gaia DR4 Proper-Motion Test}\label{sec:test}
\paragraph{Definition} For each candidate, we fix the distance and aperture using the DR11 imaging before applying the \gaia\ DR4 selection criteria in Table~\ref{tab:method}. We use the parallax cut only to exclude sources clearly in the foreground and do not impose a color--magnitude cut on the \gaia\ sample.

We count the sources satisfying the cuts in Table~\ref{tab:method} ($N_{\rm sel}$) and the members of the largest co-moving group among them ($N_{\rm grp}$) in the candidate aperture and \NRand\ nearby comparison apertures. A candidate passes if, for each count, at most two comparison apertures match or exceed its count ($p<0.01$). Because candidates are imaging peaks and comparison apertures are not, $p$ measures relative rank rather than a calibrated false-positive probability. We use control samples to measure the empirical pass rate.

The outcome depends on the aperture. An aperture larger than a co-moving group dilutes it, because the comparison counts and their scatter grow with area while the excess does not (Section~\ref{sec:systems}).

\begin{figure*}
\centering
\includegraphics[width=\textwidth]{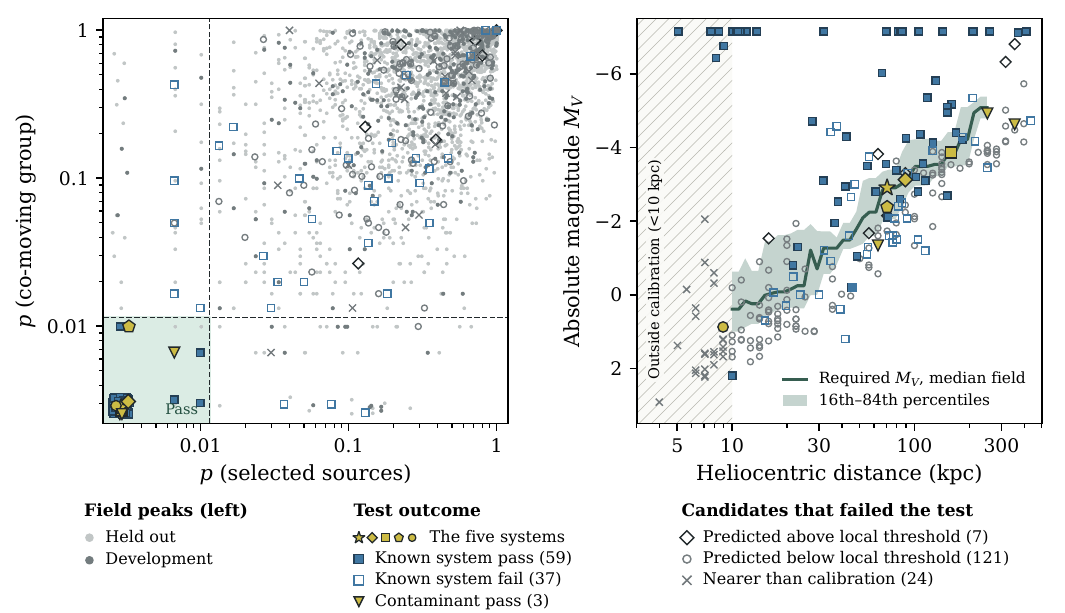}
\caption{The \gaia\ DR4 proper-motion test (left) and its sensitivity (right).
\textit{Left:} $p$ values of the two counts for the candidates, the known systems, and the field peaks: the number of selected sources (horizontal) and the size of the largest co-moving group (vertical). A candidate passes in the shaded region ($p<0.01$ for both). Gray points are field peaks, squares are known systems, yellow symbols are the eight candidates that pass, and open gray symbols and crosses are the candidates that fail. Most of the \NNullTwoPass\ held-out field peaks that pass lie beneath other symbols in the lower-left corner. The $p$ values occur in steps of $1/301$; points at the minimum are shifted slightly for visibility.
\textit{Right:} Absolute magnitude against heliocentric distance for the candidates and known systems. The solid curve and band summarize modeled limiting magnitudes for the count test (median and 16th--84th percentiles), not the plotted magnitudes. Each limit uses the local background and the fraction of light in the aperture for a candidate at a similar distance (Appendix~\ref{sec:sens}). Hatching marks distances nearer than the closest calibrator (\DCalMin\,kpc). Open diamonds and circles mark failed candidates predicted above and below their own local thresholds, and crosses mark candidates nearer than \DCalMin\,kpc. The five systems carry the same symbols in Figure~\ref{fig:context}, and inverted triangles mark the three contaminants. Candidate magnitudes come from the search fit, not Table~\ref{tab:passes}. Systems brighter than $M_V\simeq-7$ are plotted at the upper edge.}
\label{fig:calib}
\end{figure*}

\paragraph{Controls} We developed the test using a preliminary candidate list, known satellites and star clusters, and \NNullOne\ imaging peaks away from known systems (Figure~\ref{fig:calib}). We then fixed the test and evaluated it on \NNullTwo\ held-out imaging peaks (Table~\ref{tab:method}; Appendix~\ref{app:controls}). Eleven passed (\RateNullTwo\%), meeting our prespecified 1\% limit. Because some held-out peaks overlap the preliminary candidate list, we also examined the \NNullClean\ peaks outside the search-entry sample, a subset defined afterward. Seven passed (\RateNullClean\%). Rejected search entries matched to the candidates in imaging significance predict \ExpMatched\ passes among \NCand\ candidates, compared with \ExpRandLo--\ExpRandHi\ from random positions in the same fields. Most rejected entries that pass trace star clusters, Magellanic associations, or populations around large galaxies.

\begin{deluxetable*}{llrrrr@{\hspace{5pt}}rrcccc>{\raggedright\arraybackslash}p{1.75cm}}
\tabletypesize{\scriptsize}\tablewidth{0pt}\setlength{\tabcolsep}{1.6pt}
\tablecaption{\gaia\ DR4 results for the eight passing DR11 candidates, before and after the extragalactic screen\label{tab:passes}}
\tablehead{\colhead{LSDR11} & \colhead{Name} & \colhead{$D$} & \colhead{$\sqrt{\mathrm{TS}}$} & \colhead{$M_V$} &
\colhead{$r_h$} & \colhead{$N_\mathrm{sel}$} & \colhead{$N_\mathrm{grp}$} & \colhead{$n_{\geq}$} &
\colhead{After Screen} & \colhead{$\mu$} & \colhead{$\mu_\mathrm{reflex}$} & \colhead{Classification} \\
\colhead{} & \colhead{} & \colhead{(kpc)} & \colhead{} & \colhead{(mag)} & \colhead{(pc)} & \colhead{(median)} & \colhead{(median)} &
\colhead{(sel, grp)} & \colhead{$N_\mathrm{sel}$, $N_\mathrm{grp}$} & \colhead{(\masyr)} & \colhead{(\masyr)} & \colhead{}}
\startdata
\cutinhead{The five remaining systems (Section~\ref{sec:systems})}
J1446$-$0523 & Virgo IV & 58 & 13.2 & $-$4.2 & 121 & 68 (37) & 48 (24) & 0, 0 & 63, 47 & $(-0.30\pm0.03,\,-1.12\pm0.02)$ & $(-0.50, -0.54)$ & dwarf galaxy$^{a}$ \\
J1841+7540 & Draco III & 158 & 6.1 & $-$3.8 & 68 & 9 (2) & 8 (1) & 0, 0 & 9, 8 & $(+0.01\pm0.04,\,+0.30\pm0.04)$ & $(-0.12, +0.12)$ & dwarf candidate \\
J2157$-$3242 & Piscis Austrinus I & 81 & 8.5 & $-$3.1 & 54 & 18 (7) & 11 (3) & 0, 0 & 15, 10 & $(-0.04\pm0.12,\,-0.26\pm0.10)^{c}$ & $(+0.11, -0.56)$ & dwarf candidate \\
J1206$-$8059 & Chamaeleon IV & 68 & 9.1 & $-$2.3 & 27 & 16 (7) & 8 (2) & 0, 2 & 16, 8 & $(-0.05\pm0.05,\,-0.12\pm0.05)$ & $(-0.37, +0.24)$ & marginal dwarf candidate \\
J1042$-$4226 & Legacy 1 & 10 & 6.7 & +0.9 & 2.3 & 193 (136) & 66 (25) & 0, 0 & 193, 66 & $(-3.33\pm0.04,\,+1.53\pm0.04)$ & $(-1.84, -0.80)$ & star cluster candidate \\
\cutinhead{Astrophysical contaminants}
J0338$-$2306 & NGC 1395 field & 251$^{b}$ & 13.2 & $-$5.5 & 244 & 14 (4) & 14 (3) & 0, 0 & 7, 7 & $(-0.18\pm0.08,\,+0.02\pm0.07)$ & $(+0.14, -0.13)$ & likely NGC 1395 association \\
J2303+2211 & \nodata & 355$^{b}$ & 5.5 & $-$4.7 & 231 & 6 (1) & 6 (1) & 0, 0 & 1, 1 (fails) & $(+0.04\pm0.06,\,+0.03\pm0.06)$ & $(+0.05, -0.07)$ & background quasars \\
J0231$-$7355 & ICA 57 & 63$^{b}$ & 5.3 & $-$0.9 & 17 & 52 (5) & 50 (3) & 1, 1 & 51, 50 & $(+1.61\pm0.01,\,-0.99\pm0.01)$ & $(+0.56, -0.22)$ & young Magellanic Bridge association \\
\enddata
\tablecomments{\textit{Gaia test.} $N_\mathrm{sel}$ counts the selected sources in the candidate's aperture (Table~\ref{tab:method}), and $N_\mathrm{grp}$ counts sources in its largest co-moving group. Parentheses give the medians in \NRand\ nearby comparison apertures. For each count, $n_{\geq}$ is the number of comparison apertures that match or exceed the candidate. A candidate passes when both are at most two, that is, $p=(1+n_{\geq})/301<0.01$. Chamaeleon~IV passes at the limit, with $n_{\geq}=2$ for its co-moving group. The two counts under ``After Screen'' come from repeating the test after removing Gaia-flagged extragalactic sources from the candidate's and the comparison apertures alike. \NScreenSurviveWordCap\ candidates still pass. The motion $\mu$ is the weighted mean of the sources in the largest mutually consistent set (Appendix~\ref{app:controls}). $\mu_\mathrm{reflex}$ is the solar reflex motion at the original search distance.
\endgraf\smallskip\noindent\textit{DR11 imaging.} $\sqrt{\mathrm{TS}}$ gives the imaging-search significance. For the first four systems, $D$ is the refitted distance, and $M_V$ and the azimuthally averaged half-light radius $r_h$ are evaluated there (Section~\ref{sec:systems}). These distances depend on the assumed stellar population. The offsets of the 16th and 84th percentiles of $r_h$ from the median are $^{+\rhHiVirIV}_{-\rhLoVirIV}$, $^{+\rhHiDraIII}_{-\rhLoDraIII}$, $^{+\rhHiPsaI}_{-\rhLoPsaI}$, $^{+\rhHiPSfourtwotwo}_{-\rhLoPSfourtwotwo}$, and $^{+\rhHiPSeighteightsix}_{-\rhLoPSeighteightsix}$\,pc for the five systems in the order listed. For J1042$-$4226, $D$ is the distance of its old, metal-poor isochrone fit, and $M_V$ and $r_h$ are scaled to it from the \DsearchPSeighteightsix\,kpc search distance at fixed apparent brightness and angular size; its population fits span 10--14\,kpc. For the three contaminant fields, $D$, $M_V$, and $r_h$ describe the DR11 satellite-model fit to the imaging peak. The test used the search distance and a fixed aperture, which are \TestInputs\ for the eight rows in order. The machine-readable catalog gives coordinates, search distances, and test apertures for the eight passing candidates.
\endgraf\smallskip\noindent$^{a}$Virgo~IV is spectroscopically confirmed in the companion Letter \citep{wechsler2026virgo4}.
\endgraf\noindent$^{b}$Distance of the satellite-model fit to the imaging peak, not the distance of the population identified.
\endgraf\noindent$^{c}$For Piscis Austrinus~I, the inferred motion is particularly sensitive to source selection. See Section~\ref{sec:systems} for estimates from photometrically favored members.}
\end{deluxetable*}

\section{Results}\label{sec:results}
\NCandPassWord\ of the \NCand\ candidates passed the proper-motion test (Table~\ref{tab:passes}): one group of quasars (Section~\ref{sec:exgal}), two other astrophysical contaminants (Section~\ref{sec:fp}), and five systems (Section~\ref{sec:systems}).

\begin{figure*}[!t]
\centering
\includegraphics[width=\textwidth]{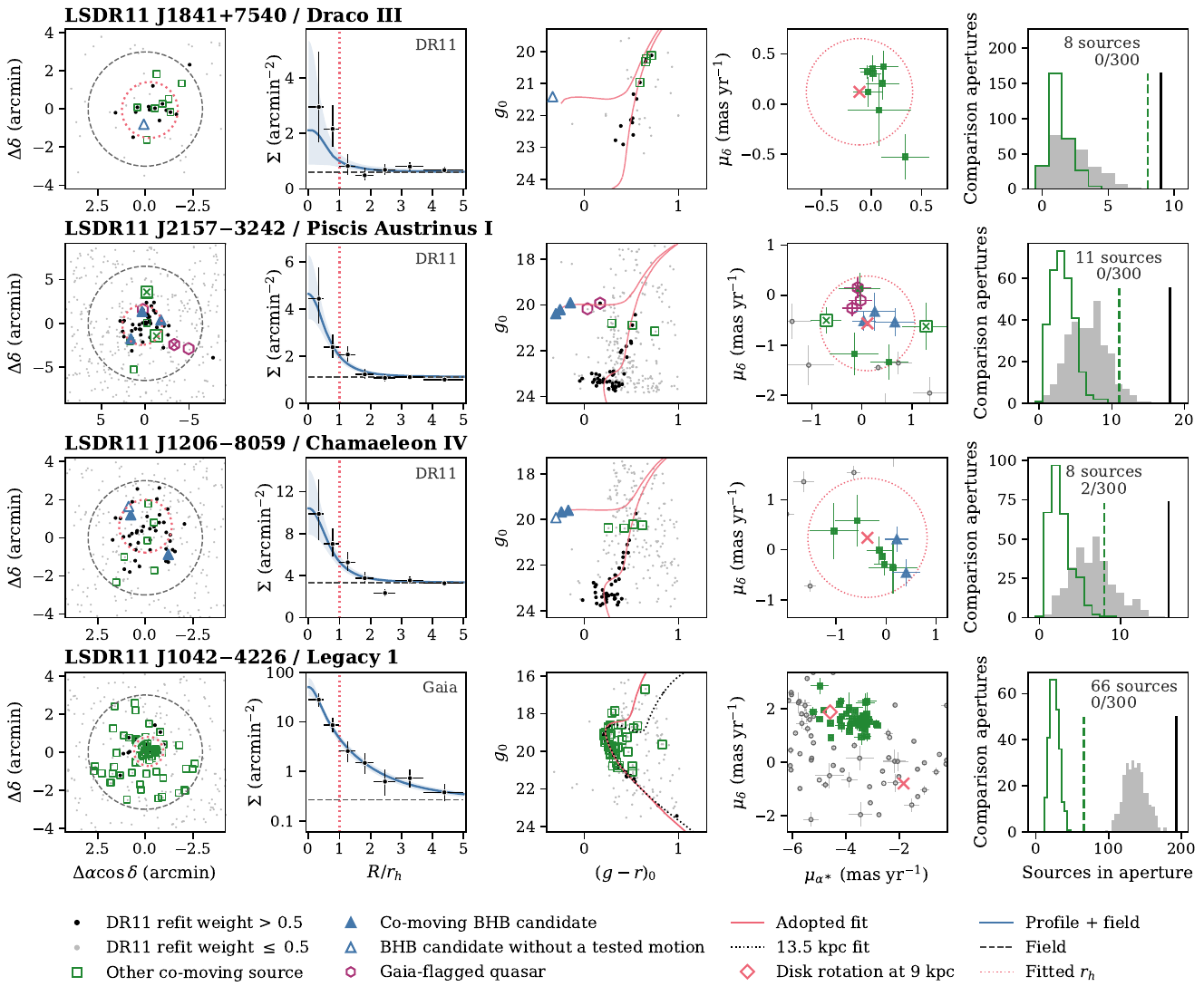}
\caption{DR11 imaging and \gaia\ DR4 proper motions before the extragalactic screen. The companion Letter shows Virgo~IV.
Green squares, filled blue triangles, and magenta hexagons mark co-moving sources, distinguishing blue horizontal-branch (BHB) candidates and flagged quasars from the rest. Open triangles mark untested BHB candidates with no \gaia\ match within $1''$ (Draco~III) or unreliable astrometry (Chamaeleon~IV).
\textit{First column:} DR11 stars passing the search isochrone filter or with refitted imaging weights above 0.5. Black dots in columns one and three mark weights above 0.5. Dashed and dotted circles mark the test aperture and fitted $r_h$, respectively.
\textit{Second:} Surface densities in circular annuli about the fitted center, using unweighted DR11 stars passing the search isochrone filter with a coverage correction, or motion-selected \gaia\ stars for Legacy~1 (log scale). Bars show bin widths and 68\% Poisson intervals. Blue curves and bands show the median and central 68\% of the azimuthally averaged Plummer or King fits including the field (dashed).
\textit{Third:} DR11 color--magnitude diagrams inside the aperture, with the adopted PARSEC isochrones in red \citep{bressan2012}. The dotted curve shows the alternative 13.5\,kpc fit for Legacy~1. Crosses in columns one and four mark three Piscis Austrinus~I sources without DR11 search counterparts within $1''$ (one extended quasar and two masked sources).
\textit{Fourth:} Proper motions with $1\sigma$ errors. Gray circles mark other selected sources. The red cross and dotted circle show the solar reflex motion and 400\,\kms\ window at the search distance. The test allows $3\sigma$ deviations. For Legacy~1 the window extends beyond the panel.
\textit{Fifth:} Selected counts (gray) and largest group sizes (green) in \NRand\ comparison apertures. Black and green vertical lines mark the candidate values. Labels give the group size and the fraction of apertures matching or exceeding it.}
\label{fig:systems}
\end{figure*}

\subsection{Extragalactic source screen}\label{sec:exgal}

Because quasars have proper motions near zero, several can mimic a distant satellite with a small apparent motion. For each of the eight passing candidates, we repeated the test after removing, from the candidate and its \NRand\ comparison apertures, sources that \gaia\ DR4 includes in its celestial reference frame (Gaia-CRF4; \citealt{gaiacrf4}), flags as AGN-like variables \citep{carnerero2026}, or classifies as quasars or galaxies \citep{delchambre2023,creevey2026,jamal2026}.

Only LSDR11 J2303+2211 failed after screening (Table~\ref{tab:passes}). Five of its six co-moving sources are Gaia-CRF4 quasars with SDSS~DR17 \citep{sdssdr17} or DESI~DR1 \citep{desidr1} redshifts of 1.6--2.5.
The imaging peak comprises 14 different DR11 sources, none identified as extragalactic by DESI~DR1 or \gaia\ DR4, explaining why it survived the grade-B screen (Section~\ref{sec:cands}).
The quasars explain the \gaia\ pass, but the imaging peak ($\sqrt{\mathrm{TS}}=5.5$) remains unexplained.

\subsection{Astrophysical contaminants}\label{sec:fp}

\paragraph{NGC~1395} LSDR11 J0338$-$2306 lies $5.9'$ from the center of the elliptical galaxy NGC~1395, at the edge of its DR11 mask. The imaging peak and \gaia\ group trace different sources, both likely associated with the galaxy.

The imaging peak traces the outskirts of NGC~1395's rich globular-cluster system \citep{escudero2018}. Its faint point sources ($g\approx22$--24) have globular-cluster colors and decline in surface density with galactocentric distance.

The \gaia\ group consists of brighter sources, most of them inside the mask. The extragalactic screen removes seven of its 14 sources, all of them Gaia-CRF4 sources. The seven that remain have $G\approx20.7$--21 and proper motions consistent with zero; the comparison apertures have a median of one such source. They belong to a concentration of 16 sources of similar brightness and no measurable motion within $5.5'$ of the galaxy, where the surrounding field predicts two.
Archival VLT/MUSE spectra \citep{bacon2010muse} of two of the 16, one of them in the passing group, show line-of-sight velocities within 400\,\kms\ of the galaxy's and absorption lines narrower than those of the surrounding galaxy light.
At about 24\,Mpc \citep{tully2013}, sources this bright would be among the galaxy's brightest globular clusters or ultra-compact dwarfs.

\paragraph{ICA~57} LSDR11 J0231$-$7355 coincides with ICA~57, a known young association in the Magellanic Bridge \citep{battinelli1992,bica2008}.
The \gaia\ group traces a blue main sequence and shares the proper motion of nearby young Bridge stars.

\begin{figure*}[!t]
\centering
\includegraphics[width=\textwidth]{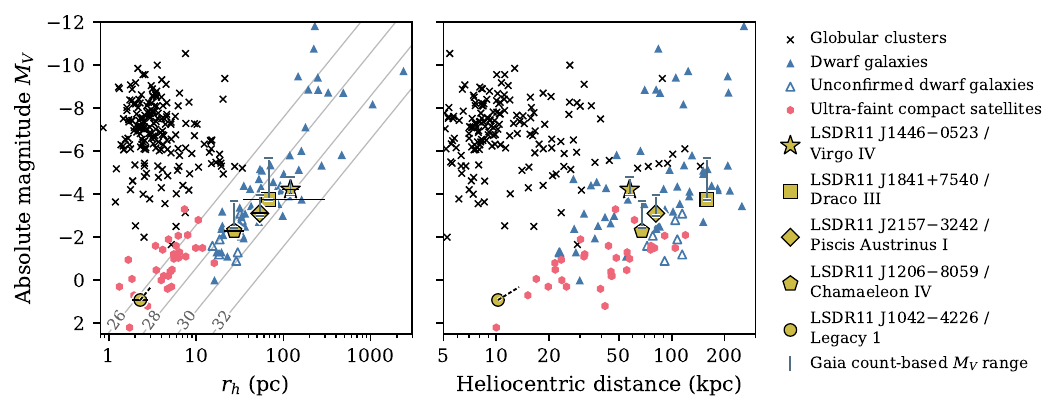}
\caption{Sizes, luminosities, and distances of the five systems discussed in Section~\ref{sec:systems}, compared with Milky Way satellites.
\textit{Left:} Absolute $V$-band magnitude versus azimuthally averaged half-light radius. Gray lines mark constant mean $V$-band surface brightness within the half-light radius, labeled in mag\,arcsec$^{-2}$.
\textit{Right:} Absolute $V$-band magnitude versus heliocentric distance. We classify comparison objects from the Local Volume Database \citep{pace2025} following the scheme of \citet{cerny2026a,cerny2026b}. \NCtxOutLeftWord\ comparison objects fall outside the left panel and \NCtxOutRight\ outside the right.
Yellow symbols show the DR11 absolute magnitudes from Table~\ref{tab:passes}. Horizontal black bars span the 16th to 84th percentiles of the fitted half-light radius.
For Virgo~IV and the three dwarf-galaxy candidates, vertical blue-gray bars give a separate luminosity estimate from \gaia\ counts: the excess of selected sources over the median in nearby apertures. Each range reflects the 16th to 84th percentiles of the aperture-corrected excess per unit luminosity among calibrators whose catalog distance moduli lie within 0.75\,mag of the candidate's refitted distance modulus. These bars are an independent estimate, not the uncertainty of the yellow symbols. The ranges omit counting uncertainty, and selection for a \gaia\ excess favors brighter inferred luminosities.
For the star cluster candidate \NamePSeighteightsix, the circle shows the values at the \DPSeighteightsix\,kpc distance of the old, metal-poor fit. The dashed segment shows how its inferred absolute magnitude and physical radius change at fixed apparent brightness and angular size, out to the younger, more metal-rich fit at 13.5\,kpc. We do not show a luminosity range based on \gaia\ counts for this object.}
\label{fig:context}
\end{figure*}

\subsection{The five remaining systems}\label{sec:systems}

Of the five systems, Virgo~IV is a confirmed dwarf galaxy, three are dwarf-galaxy candidates, and one is a faint star cluster candidate (Figures~\ref{fig:systems} and \ref{fig:context}).

The test used search distances derived from a composite 10--12\,Gyr isochrone on a 0.25\,mag distance-modulus grid.
For Virgo~IV and the three dwarf-galaxy candidates, we refitted distances on a 0.05\,mag grid using single isochrones spanning 10--13.5\,Gyr and $Z=0.0001$--$0.0002$ (\citealt{bressan2012}; Table~\ref{tab:passes}).
We fitted elliptical Plummer profiles to individual DR11 stars, allowing a free center and a background gradient. The median recovered circularized half-light radius of injected systems agrees with the input to within 10\%.

For the star cluster candidate, DR11 traces only the core. We therefore fitted a King~\citeyearpar{king1962} profile to co-moving \gaia\ DR4 stars, using their half-number radius as a proxy for the half-light radius.

The original test apertures span \ApRhMin--\ApRhMax\ fitted half-light radii. We also repeated the test on a grid of apertures from $2'$ to $13.5'$, with the same comparison positions and search distances. Each of the five systems passes at every aperture from $2'$ up to a maximum: $\ApPassMaxVirIV'$ for Virgo~IV, $\ApPassMaxDraIII'$ for Draco~III, $\ApPassMaxPsaI'$ for Piscis Austrinus~I, $\ApPassMaxPSfourtwotwo'$ for Chamaeleon~IV, and $\ApPassMaxPSeighteightsix'$ for Legacy~1.

\paragraph{LSDR11 J1446$-$0523 / Virgo~IV} Of the 68 selected \gaia\ sources in this field, 48 share a proper motion, compared with a median of 24 in nearby comparison apertures.
The imaging search placed it at \DsearchVirIV\,kpc. Our refit gives $m-M=\DMVirIV$ (\DVirIV\,kpc) for a 13.5\,Gyr population, with distance moduli of \DMVirIVLo--\DMVirIVHi\ across the 12 and 13.5\,Gyr isochrones.

DESI~DR1 spectroscopy \citep{desidr1} reveals two populations in the \gaia\ co-moving group. Of the \NVelSelVirIV\ stars with measured velocities, \NVelMemVirIV\ are consistent with Virgo~IV ($\VelMemLoVirIV$ to~$\VelMemHiVirIV$\,\kms) and \NVelOtherVirIV\ with the Sagittarius stream ($\VelOtherLoVirIV$ to~$\VelOtherHiVirIV$\,\kms).

Requiring every pair of stars to have mutually consistent proper motions reduces the group from \NGrpVirIV\ to \NMuVirIV\ sources, retaining all \NVelMemVirIV\ Virgo~IV stars and none of the \NVelOtherVirIV\ Sagittarius stars. We adopt the mean proper motion of these \NMuVirIV\ sources (Table~\ref{tab:passes}), which agrees with that of the \NVelMemVirIV\ spectroscopic members alone. However, \ClqGeVirIV\ of \NRand\ comparison apertures contain equally large or larger mutually consistent groups (Appendix~\ref{app:controls}). The stronger \gaia\ evidence for Virgo~IV is its excess of selected sources (\NSelVirIV\ against a median of \NSelMedVirIV), unmatched by any comparison aperture.

A companion Letter presents the spectroscopic confirmation of Virgo~IV as a dwarf galaxy \citep{wechsler2026virgo4}. Because a common motion in \gaia\ DR3 was one reason for including Virgo~IV, its DR4 pass is not an independent test.

\paragraph{\NameDraIII} \citet{smith2026} reported Draco~III in UNIONS at a distance of $130\pm30$\,kpc.
Our DR11 search independently identified the system, with a center $0.9'$ from theirs and a distance of \DDraIII\,kpc, consistent with their estimate.
Only Draco~III passes among the four independently recovered systems (Section~\ref{sec:cands}).

Within our $3'$ aperture, eight of the nine selected sources share a proper motion, compared with a median of one in the comparison apertures (Figure~\ref{fig:systems}, top row).
All eight are among the candidate members that \citet{smith2026} identified in \gaia\ DR3, and the DR4 motion of the system, \MuDraIII\,\masyr\ (Table~\ref{tab:passes}), agrees with the DR3 value of $(-0.10,+0.29)$\,\masyr.
\citet{smith2026} also give an alternative distance of 90\,kpc based on one blue horizontal-branch candidate. That star lies outside our aperture; its DR4 proper motion differs from that of the system by \DraBHBSep\,\masyr\ ($\chi^2=\DraBHBChi$ for two components), casting doubt on its membership. A second, identified in DR11 inside our aperture, has no \gaia\ counterpart (Figure~\ref{fig:systems}).

The eight co-moving stars form a narrow sequence in \gaia\ color and magnitude.
Four also lie on the red giant branch in the DR11 imaging; the search excluded the other four because of bright-star masks or its color cut.
We infer $M_V=\MVdrDraIII$ and a half-light radius of $\rhDraIII^{+\rhHiDraIII}_{-\rhLoDraIII}$\,pc from DR11, consistent with the UNIONS estimates of $M_V=-4.0$ and 51\,pc.
Our data give only a weak upper bound on its size, but both sets of estimates place Draco~III among the ultra-faint dwarfs (Figure~\ref{fig:context}).

\paragraph{\NamePsaI} Eleven of the 18 selected sources share a proper motion, compared with a median of three in the comparison apertures (Figure~\ref{fig:systems}, second row).
Three have the DR11 colors and magnitudes expected for blue horizontal-branch stars at \DPsaI\,kpc, with refitted imaging membership weights of 0.89--1.00.
\gaia\ DR4 classifies all three as stars, including two classified as quasars in DR3.
After removing three other sources flagged as extragalactic, we find ten sources in the largest co-moving group, including all three horizontal-branch candidates, compared with a median of two in screened comparison apertures.

The inferred proper motion of Piscis Austrinus~I is particularly sensitive to which stars we include.
Two of the five sources used to estimate the mean proper motion in Table~\ref{tab:passes} are flagged as quasars.
After removing flagged sources and repeating the selection, only one of the original five contributes to the new mean of \MuScrPsaI\,\masyr.

We can also estimate the proper motion using the three blue horizontal-branch candidates, which have high membership weights from the imaging alone.
Their proper motions are mutually consistent, with a weighted mean of $(+0.21\pm0.18,\,-0.48\pm0.15)$\,\masyr.
Including the only other unflagged selected source with a refitted imaging membership weight above 0.5 gives $(+0.17\pm0.17,\,-0.37\pm0.13)$\,\masyr.

The DR11 search detected this system at \DsearchPsaI\,kpc with $\sqrt{\mathrm{TS}}=8.5$, and the readers assigned it grade A.
At the refit distance of \DPsaI\,kpc, it has $M_V=\MVadoptPsaI$ and a half-light radius of $\rhPsaI^{+\rhHiPsaI}_{-\rhLoPsaI}$\,pc.
It is comparable in both luminosity and size to Reticulum~III (\citealt{drlicawagner2015}; $M_V=-3.3$, $r_h=62$\,pc in \citealt{pace2025}) and more extended than compact star clusters of similar luminosity (Figure~\ref{fig:context}).
The imaging is consistent with an old, metal-poor population.
We propose the name Piscis Austrinus~I if the system is confirmed as a dwarf galaxy.
Spectroscopy of the three blue horizontal-branch candidates could test their membership and provide a first metallicity measurement for the system.

\paragraph{\NamePSfourtwotwo} The DR11 search detects a grade-A overdensity at $\sqrt{\mathrm{TS}}=9.1$. At the refitted distance of \DPSfourtwotwo\,kpc, the system has $M_V=\MVdrPSfourtwotwo$ and a half-light radius of $\rhPSfourtwotwo^{+\rhHiPSfourtwotwo}_{-\rhLoPSfourtwotwo}$\,pc (Figure~\ref{fig:context}).

\gaia\ DR4 identifies eight co-moving sources (Figure~\ref{fig:systems}, third row), only two of which are among the 44 DR11 stars with refitted imaging membership weights above 0.5. Both are blue horizontal-branch candidates. Of the remaining 42 high-weight stars, 34 are fainter than $g_0=22$. A third blue horizontal-branch candidate has a compatible motion but unreliable \gaia\ astrometry.

The \gaia\ detection is marginal. Two of \NRand\ comparison apertures contain groups at least as large as that of Chamaeleon~IV. When we repeat the test with different sets of \NRand\ comparison apertures, Chamaeleon~IV passes in \RedrawChaIV\% of the trials (Appendix~\ref{app:controls}). In a subsequent check using aperture radii of $2'$ and $2.5'$, no comparison aperture matches either count. At $3.5'$, Chamaeleon~IV no longer meets the detection criteria.

The group survives the extragalactic screen (Table~\ref{tab:passes}), although its motion is consistent with a distant background population. For one of the two co-moving horizontal-branch candidates, the combined \gaia\ classifier favors a quasar, while the low-resolution BP/RP (XP) spectra alone give a stellar probability of \ChaSpecStar\ \citep{jamal2026}. Neither is decisive at $G\approx\ChaHBG$. The source lacks the class label used in our screen. Requiring a combined stellar probability of at least 0.5 leaves seven co-moving sources, insufficient to pass.

The field lies near the Chamaeleon clouds ($b=\ChaLat^\circ$, $E(B-V)=\ChaEBV$; \citealt{schlegel1998}). A dust hole unresolved by the $6'$ reddening map could mimic the imaging excess by making dereddened stars appear too blue and bright. We tested this possibility using M dwarfs, whose nearly constant intrinsic $g-r$ provides a local reddening diagnostic if most lie behind the dust.

In \ChaNCompDust\ non-overlapping $3'$ apertures $12'$--$80'$ from the candidate, we counted faint blue sources ($22<g_0<23.75$, $0.05<(g-r)_0<0.45$). Their counts correlate with the inferred dust-hole depth ($r=\ChaHoleCorr$ across \ChaNCompM\ apertures with at least ten M dwarfs). However, the \ChaNMdwarf\ M dwarfs at the candidate imply a depth of $\ChaHoleE\pm\ChaHoleErr$\,mag, with a field-to-field scatter of \ChaHoleScat\,mag. Even a hole of \ChaHoleAllow\,mag, two standard deviations above the measured depth, would increase the expected count by only \ChaHolePct\%. The candidate contains \ChaBoxN\ faint blue sources, three times the field mean and more than any comparison aperture.

We propose the name Chamaeleon~IV if spectroscopy confirms the system as a dwarf galaxy, with the numeral chosen to avoid confusion with the Chamaeleon~I--III molecular clouds.

\paragraph{\NamePSeighteightsix} \gaia\ DR4 finds 66 sources sharing a proper motion in the $3'$ aperture, compared with a median of 25 in the comparison apertures (Figure~\ref{fig:systems}, bottom row).
The motion of the system, \MuLegI\,\masyr, agrees with the DR3 measurement \citep{gaiadr3}.
We did not find a cluster within $10'$ in the catalogs of \citet{harris1996,kharchenko2013,bica2019,cantatgaudin2020,hunt2023,pace2025}.
We propose the name Legacy~1, after the Legacy Surveys imaging in which it was found, if the system is confirmed as a star cluster.

The DR11 color--magnitude diagram admits two nearly equally good fits: an old, metal-poor population near 10\,kpc (10\,Gyr, $[\mathrm{M/H}]=-1.4$) and a younger, more metal-rich one near 13.5\,kpc (4\,Gyr, $[\mathrm{M/H}]=-0.4$; Figure~\ref{fig:systems}; \citealt{bressan2012}).
The \NPlxWone\ co-moving stars within $1'$ have a mean DR4 parallax of $\PlxWone\pm\PlxErrWone$\,mas after the catalog bias correction (0.047\,mas before; \citealt{fabricius2026}), which favors the nearer fit.
The co-moving group includes two candidate red giants. We use their \gaia\ low-resolution metallicities \citep[from the GSP-Phot pipeline;][]{creevey2026} only in a relative sense, because the absolute values are unreliable. They are higher than those of nearly all comparable giants in four globular clusters with $-1.5\leq[\mathrm{Fe/H}]\leq-1.1$, which favors the more metal-rich fit if the stars are members.
Because the parallax correction is provisional and foreground contamination is possible, we adopt 10--14\,kpc and do not favor either fit.
At \DPSeighteightsix\,kpc the system has $M_V=\MVdrPSeighteightsix$, a half-light radius of \rhPSeighteightsix\,pc, and a core radius of \rcWone\,pc, comparable to the faint cluster candidate DELVE~7 \citep{tan2026}.

The measured proper motion puts Legacy~1 on a prograde orbit for any heliocentric radial velocity between $-300$ and $+300$\,\kms\ at either distance (\texttt{galpy}, \citealt{bovy2015}; potential of \citealt{mcmillan2017}).
The orbit is disk-like, with eccentricity below 0.4 and maximum height above the Galactic plane below 4\,kpc, for radial velocities of $+25$ to $+150$\,\kms\ at 10\,kpc and $+100$ to $+150$\,\kms\ at 13.5\,kpc.
\gaia\ DR4 reports $+101\pm12$\,\kms\ for one of the two candidate giants, from a spectrum with a signal-to-noise ratio of about 2; this is consistent with a disk-like orbit at either distance.
Three of the 12 faint globular clusters and none of the 17 ultra-faint compact satellites in the Local Volume Database \citep{pace2025} are on prograde orbits that meet the same criteria, and the faintest of those three, Pfleiderer~2 \citep{ceccarelli2026}, is 3.4\,mag brighter than Legacy~1 at \DPSeighteightsix\,kpc.

\subsection{Robustness and candidates that fail}\label{sec:fail}
\NCandPassDRthree\ of the eight candidates also pass the same test in \gaia\ DR3; Piscis Austrinus~I, Chamaeleon~IV, and the NGC~1395 field pass only in DR4 (Appendix~\ref{sec:dr3}). With every DR4 parallax and proper-motion uncertainty multiplied by 1.3, seven of the eight still pass; the quasar group does not.

\gaia's $G<21$ limit makes the test less sensitive to faint or distant satellites. To quantify this effect, we used known dwarf galaxies and ultra-faint compact satellites to estimate the median \gaia\ source excess as a function of luminosity and distance (Appendix~\ref{sec:sens} and Figure~\ref{fig:calib}, right). Based on their imaging properties, we would have expected all four dwarf systems that passed the test to fall below the local count threshold. In each case, the observed excess was larger than predicted.

A failed test therefore does not rule out an individual satellite. Of the \NCandFail\ candidates that failed, \NUnderpowered\ had predicted excesses below the local threshold and \NNearer\ were closer than the nearest calibrator. We can, however, use the distribution of \gaia\ counts to constrain the satellite fraction. Of the \NUnderpowered, \NFar\ lie beyond 30\,kpc and failed the count test. Under our adopted background and luminosity calibrations, their \gaia\ counts favor a satellite fraction below one half (Appendix~\ref{sec:sens}).

\section{Summary}\label{sec:summary}
We tested \NCand\ Milky Way satellite candidates from the DESI Legacy Imaging Surveys DR11 for an excess of \gaia\ DR4 sources compatible with the candidate's distance and for a group among them sharing a proper motion. The test we defined recovered \NKnownSysPass\ of \NKnownSys\ known satellites and star clusters, and has few false positives: just (\RateNullTwo\% of held-out imaging peaks passed (\NNullTwoPass\ of \NNullTwo)

\NCandPassWord\ candidates passed the defined test, compared with \ExpMatched\ expected from rejected search entries matched in imaging significance. Five are plausible Milky Way systems, including three new candidates (Figures~\ref{fig:systems} and \ref{fig:context}):
\begin{enumerate}
\item \textbf{\NamePsaI} is a dwarf-galaxy candidate at \DPsaI\,kpc whose co-moving group includes three blue horizontal-branch candidates and whose size is characteristic of ultra-faint dwarf galaxies.
\item \textbf{\NamePSfourtwotwo} is a marginal dwarf-galaxy candidate at \DPSfourtwotwo\,kpc. Two blue horizontal-branch candidates share a proper motion, although that motion is also consistent with a distant background population.

\item \textbf{\NamePSeighteightsix} is an unusually faint, compact star cluster candidate whose imaging admits an old, metal-poor population near 10\,kpc or a younger, more metal-rich population near 13.5\,kpc.
\end{enumerate}

Our search also identified Virgo~IV, spectroscopically confirmed as a dwarf galaxy in a companion Letter \citep{wechsler2026virgo4}, and independently recovered Draco~III, reported by UNIONS \citep{smith2026}. Three of the eight passing candidates trace other populations: background quasars, sources likely associated with NGC~1395, and the young Magellanic Bridge association ICA~57.

The predicted \gaia\ source excess fell below the local detection threshold for all four dwarf systems that passed and for \NUnderpowered\ of the \NCandFail\ candidates that failed. A failed test therefore does not rule out an individual candidate. Beyond 30\,kpc, the source counts among the \NFar\ below-threshold candidates that failed favor a satellite fraction below one half, conditional on the adopted background and luminosity calibrations (Appendix~\ref{sec:sens}). The fraction remains uncertain because few known satellites have comparably low imaging significance. Within 30\,kpc, the test recovers 17 of 23 known systems, including Ursa Major~III and Segue~1. However, the same foreground stars can contribute to both the imaging and \gaia\ overdensities, making it difficult to infer the satellite fraction among the remaining candidates.

Spectroscopy can test the nature of the four unconfirmed systems. For Piscis Austrinus~I, Draco~III, and Chamaeleon~IV, an intrinsic spread in iron abundance \citep{cerny2026a,cerny2026b} or a velocity dispersion exceeding that expected from the stellar mass alone \citep{wolf2010}, after accounting for binaries and interlopers, would support a dwarf-galaxy interpretation. With only about ten co-moving sources brighter than $G=21$ in each, the first spectra may yield only an upper limit on the dispersion \citep{thibodeaux2026}, as in DELVE~8 \citep{overdeck2026}. For Chamaeleon~IV, spectra would also show whether the two co-moving blue horizontal-branch candidates are stars with consistent velocities. For Legacy~1, radial velocities of the two candidate giants would test their membership and the proposed disk-like orbit. Their metallicities could help distinguish between the two stellar populations allowed by the photometry.

\begin{acknowledgments}
This work benefited from the Gaia DR4 $\times$~Agentic AI Sprint, hosted by KIPAC and Stanford University's Center for Decoding the Universe (December 2--4, 2026), as part of the 2026 Gaia Relay. We thank the organizers and participants for their collaboration and support. This work used computing resources and data services provided by the Flatiron Institute, including the Gaia DR4 mirror and computing infrastructure supported by the Scientific Computing Core at the Flatiron Institute, a division of the Simons Foundation.  We thank Ani Chiti for helpful comments on a draft and Marla Geha for helpful discussions that informed our early search classifications.

This work received support from the Kavli Institute for Particle Astrophysics and Cosmology at Stanford and SLAC, and from the U.S. Department of Energy under contract number DE-AC02-76SF00515 to SLAC National Accelerator Laboratory. This work was performed in part at Aspen Center for
Physics, which is supported by National Science Foundation grant PHY-2210452.

This work used the resources of the SLAC Shared Science Data Facility (S3DF) at SLAC National Accelerator Laboratory. S3DF
is a shared High-Performance Computing facility, operated by SLAC, that supports the scientific and data-intensive
computing needs of all experimental facilities and programs of the SLAC National Accelerator Laboratory. SLAC is
operated by Stanford University for the U.S.\ Department of Energy's Office of Science. This research also made use of
computational resources at the National Energy Research Scientific Computing Center, a DOE Office of Science User
Facility supported by the Office of Science of the U.S. Department of Energy under Contract No. DE-AC02-05CH11231. The author is thankful for the support of the SLAC and NERSC computational teams. Some of the computing for this project was performed on the Sherlock cluster. We would like to thank Stanford University and the Stanford Research Computing Center for providing computational resources and support that contributed to these research results.

The Legacy Surveys consist of three individual and complementary projects: the Dark Energy Camera Legacy Survey (DECaLS; Proposal ID \#2014B-0404; PIs: David Schlegel and Arjun Dey), the Beijing-Arizona Sky Survey (BASS; NOAO Prop. ID \#2015A-0801; PIs: Zhou Xu and Xiaohui Fan), and the Mayall z-band Legacy Survey (MzLS; Prop. ID \#2016A-0453; PI: Arjun Dey). DECaLS, BASS and MzLS together include data obtained, respectively, at the Blanco telescope, Cerro Tololo Inter-American Observatory, NSF's NOIRLab; the Bok telescope, Steward Observatory, University of Arizona; and the Mayall telescope, Kitt Peak National Observatory, NOIRLab. Pipeline processing and analyses of the data were supported by NOIRLab and the Lawrence Berkeley National Laboratory (LBNL). The Legacy Surveys project is honored to be permitted to conduct astronomical research on I'oligam Du'ag (Kitt Peak), a mountain with particular significance to the Tohono O'odham Nation. NOIRLab is operated by the Association of Universities for Research in Astronomy (AURA) under a cooperative agreement with the National Science Foundation. LBNL is managed by the Regents of the University of California under contract to the U.S. Department of Energy. This project used data obtained with the Dark Energy Camera (DECam), which was constructed by the Dark Energy Survey (DES) collaboration. Funding for the DES Projects has been provided by the U.S. Department of Energy, the U.S. National Science Foundation, the Ministry of Science and Education of Spain, the Science and Technology Facilities Council of the United Kingdom, the Higher Education Funding Council for England, the National Center for Supercomputing Applications at the University of Illinois at Urbana-Champaign, the Kavli Institute of Cosmological Physics at the University of Chicago, Center for Cosmology and Astro-Particle Physics at the Ohio State University, the Mitchell Institute for Fundamental Physics and Astronomy at Texas A\&M University, Financiadora de Estudos e Projetos, Fundacao Carlos Chagas Filho de Amparo a Pesquisa do Estado do Rio de Janeiro, Conselho Nacional de Desenvolvimento Cientifico e Tecnologico and the Ministerio da Ciencia, Tecnologia e Inovacao, the Deutsche Forschungsgemeinschaft and the Collaborating Institutions in the Dark Energy Survey. The Collaborating Institutions are Argonne National Laboratory, the University of California at Santa Cruz, the University of Cambridge, Centro de Investigaciones Energeticas, Medioambientales y Tecnologicas-Madrid, the University of Chicago, University College London, the DES-Brazil Consortium, the University of Edinburgh, the Eidgenossische Technische Hochschule (ETH) Zurich, Fermi National Accelerator Laboratory, the University of Illinois at Urbana-Champaign, the Institut de Ciencies de l'Espai (IEEC/CSIC), the Institut de Fisica d'Altes Energies, Lawrence Berkeley National Laboratory, the Ludwig Maximilians Universitat Munchen and the associated Excellence Cluster Universe, the University of Michigan, NSF's NOIRLab, the University of Nottingham, the Ohio State University, the University of Pennsylvania, the University of Portsmouth, SLAC National Accelerator Laboratory, Stanford University, the University of Sussex, and Texas A\&M University. BASS is a key project of the Telescope Access Program (TAP), which has been funded by the National Astronomical Observatories of China, the Chinese Academy of Sciences (the Strategic Priority Research Program ``The Emergence of Cosmological Structures'' Grant \# XDB09000000), and the Special Fund for Astronomy from the Ministry of Finance. The BASS is also supported by the External Cooperation Program of Chinese Academy of Sciences (Grant \# 114A11KYSB20160057), and Chinese National Natural Science Foundation (Grant \# 12120101003, \# 11433005). The Legacy Survey team makes use of data products from the Near-Earth Object Wide-field Infrared Survey Explorer (NEOWISE), which is a project of the Jet Propulsion Laboratory/California Institute of Technology. NEOWISE is funded by the National Aeronautics and Space Administration. The Legacy Surveys imaging of the DESI footprint is supported by the Director, Office of Science, Office of High Energy Physics of the U.S. Department of Energy under Contract No. DE-AC02-05CH11231, by the National Energy Research Scientific Computing Center, a DOE Office of Science User Facility under the same contract; and by the U.S. National Science Foundation, Division of Astronomical Sciences under Contract No. AST-0950945 to NOAO.

The Siena Galaxy Atlas was made possible by funding support from the U.S. Department of Energy, Office of Science, Office of High Energy Physics under Award Number DE-SC0020086 and from the National Science Foundation under grant AST-1616414.

This research used data obtained with the Dark Energy Spectroscopic Instrument (DESI). DESI construction and operations is managed by the Lawrence Berkeley National Laboratory. This material is based upon work supported by the U.S. Department of Energy, Office of Science, Office of High-Energy Physics, under Contract No. DE--AC02--05CH11231, and by the National Energy Research Scientific Computing Center, a DOE Office of Science User Facility under the same contract. Additional support for DESI was provided by the U.S. National Science Foundation (NSF), Division of Astronomical Sciences under Contract No. AST-0950945 to the NSF's National Optical-Infrared Astronomy Research Laboratory; the Science and Technology Facilities Council of the United Kingdom; the Gordon and Betty Moore Foundation; the Heising-Simons Foundation; the French Alternative Energies and Atomic Energy Commission (CEA); the National Council of Humanities, Science and Technology of Mexico (CONAHCYT); the Ministry of Science and Innovation of Spain (MICINN), and by the DESI Member Institutions: \url{www.desi.lbl.gov/collaborating-institutions}. The DESI collaboration is honored to be permitted to conduct scientific research on I'oligam Du'ag (Kitt Peak), a mountain with particular significance to the Tohono O'odham Nation. Any opinions, findings, and conclusions or recommendations expressed in this material are those of the author(s) and do not necessarily reflect the views of the U.S. National Science Foundation, the U.S. Department of Energy, or any of the listed funding agencies.

This work has made use of data from the European Space Agency (ESA) mission {\it Gaia} (\url{https://www.cosmos.esa.int/gaia}), processed by the Gaia Data Processing and Analysis Consortium (DPAC, \url{https://www.cosmos.esa.int/web/gaia/dpac/consortium}). Funding for the DPAC has been provided by national institutions, in particular the institutions participating in the Gaia Multilateral Agreement.

Funding for the Sloan Digital Sky Survey IV has been provided by the Alfred P. Sloan Foundation, the U.S. Department of Energy
Office of Science, and the Participating Institutions. SDSS-IV acknowledges support and resources from the Center for High
Performance Computing at the University of Utah. The SDSS website is www.sdss4.org. SDSS-IV is managed by the Astrophysical
Research Consortium for the Participating Institutions of the SDSS Collaboration including the Brazilian Participation Group, the
Carnegie Institution for Science, Carnegie Mellon University, Center for Astrophysics \textbar{} Harvard \& Smithsonian, the Chilean
Participation Group, the French Participation Group, Instituto de Astrof\'isica de Canarias, The Johns Hopkins University, Kavli
Institute for the Physics and Mathematics of the Universe (IPMU) / University of Tokyo, the Korean Participation Group, Lawrence
Berkeley National Laboratory, Leibniz Institut f\"ur Astrophysik Potsdam (AIP), Max-Planck-Institut f\"ur Astronomie (MPIA
Heidelberg), Max-Planck-Institut f\"ur Astrophysik (MPA Garching), Max-Planck-Institut f\"ur Extraterrestrische Physik (MPE),
National Astronomical Observatories of China, New Mexico State University, New York University, University of Notre Dame,
Observat\'ario Nacional / MCTI, The Ohio State University, Pennsylvania State University, Shanghai Astronomical Observatory,
United Kingdom Participation Group, Universidad Nacional Aut\'onoma de M\'exico, University of Arizona, University of Colorado
Boulder, University of Oxford, University of Portsmouth, University of Utah, University of Virginia, University of Washington,
University of Wisconsin, Vanderbilt University, and Yale University.
Based on observations collected at the European Southern Observatory under ESO programme 110.2405.001 and data obtained from the ESO Science Archive Facility with DOI \url{https://doi.org/10.18727/archive/41}.

This research has made use of the VizieR catalogue access tool, CDS, Strasbourg Astronomical Observatory, France (doi:10.26093/cds/vizier; \citealt{ochsenbein2000}). This research has made use of the SIMBAD database, operated at CDS, Strasbourg, France \citep{wenger2000}, and of NASA's Astrophysics Data System Bibliographic Services.

This research uses services or data provided by the Astro Data Lab \citep{fitzpatrick2014,nikutta2020}, which is part of the Community Science and Data Center (CSDC) Program of NSF NOIRLab. NOIRLab is operated by the Association of Universities for Research in Astronomy (AURA), Inc.\ under a cooperative agreement with the U.S.\ National Science Foundation.
\end{acknowledgments}

\aiuse{AI agents including Claude (Anthropic; Opus, Fable) and ChatGPT (OpenAI; Sol, Astra) were used to assist with writing and testing analysis code, running and validating the analysis, preparing figures, and drafting and editing text under author supervision. Instances of Claude also served as reader agents that graded the diagnostic pages in the two rounds of Section~\ref{sec:cands}, the second blind to names and positions and seeded with known dwarfs as hidden controls; these grades, with the follow-up checks described there, define the candidate list tested here, while the proper-motion test and its
validation are fixed in code, and the extragalactic screen is automated. The author extensively reviewed AI-assisted code and text, checked reported numbers against the pipeline outputs, wrote or edited the full manuscript text, and takes full responsibility for the content.}

\software{\texttt{ugali} \citep{bechtol2015, drlicawagner2020},
\texttt{galpy} \citep{bovy2015},
astropy \citep{astropy2022},
numpy \citep{numpy},
scipy \citep{scipy},
pandas \citep{pandas},
matplotlib \citep{matplotlib},
healpy \citep{healpy, gorski2005},
astroquery \citep{astroquery},
dustmaps \citep{dustmaps},
fitsio}

\facilities{Gaia, Blanco (DECam), Bok (90Prime), Mayall (Mosaic-3), Mayall (DESI), Sloan, VLT:Yepun (MUSE), WISE, Astro Data Lab}

\data{Positions and proper-motion test results for the eight passing candidates are given in a machine-readable table. Among the remaining \NCandFail\ candidates, we give names and positions for the three that meet one of the two requirements. LSDR11~J0555$-$3044 meets only the source-count requirement, and LSDR11~J0803$-$0045 and LSDR11~J2245$+$3001 meet only the co-moving group requirement. We provide test results for the other 149 candidates, the held-out field peaks, and the rejected entries without names or positions.  Source-level data for Figure~\ref{fig:systems} are provided as ancillary files. Together, these files allow the pass rates quoted here to be recomputed. The code that produces the results of this work will be made available upon publication. The full candidate list, with the search code and data, will be released with the search paper.}
\appendix

\section{Control Samples}\label{app:controls}
\paragraph{Field peaks} We measured the pass rate at imaging-search peaks outside the masks around known systems. We used the sky tiles the search paper uses to measure its false-detection rate and took every unmasked peak in these tiles with $\sqrt{\mathrm{TS}}\geq\NullFloorTS$. These \NNullAll\ field peaks were not visually reviewed. Most lie below the follow-up thresholds: their median $\sqrt{\mathrm{TS}}$ is \NullMedTS, compared with \CandMedTS\ for the candidates. Field peaks have no size measurement, so they use the minimum $3'$ aperture. We drew \NNullOne\ at random for development and held out the other \NNullTwo.

\paragraph{Development} We chose the pass requirement after examining the results for a preliminary candidate list, known satellites and star clusters,\footnote{For known systems we used literature centers, distances, and sizes from the Local Volume Database v1.1.1 \citep{pace2025}. Nine search entries of known systems, mostly extended dwarfs such as Fornax and Antlia~II, are not counted because their literature centers lie far enough from the imaging peak that the comparison apertures would extend beyond the extracted \gaia\ field.} and the \NNullOne\ development field peaks (Figure~\ref{fig:calib}). \NCandPassWord\ of the \NCandPrelim\ preliminary candidates passed, and the same eight pass in the final list, so the candidates do not validate the test. Before testing the \NNullTwo\ held-out field peaks, we fixed the test and specified that at most 1\% could pass.

\paragraph{Validation} Because the group is drawn from the selected sources, the two $p$ values are strongly correlated, so we measure the joint pass rate directly and do not multiply the single-count rates. Of the held-out field peaks, \NNullTwoPass\ passed (\RateNullTwo\%; 95\% binomial interval \RateNullTwoLo--\RateNullTwoHi\%), which meets the validation requirement. This result checks the test at the $3'$ aperture and at significances mostly below the candidates'. It does not measure the pass rate at the larger apertures that \NCandApLarge\ of the candidates use; the rejected entries and random positions below do.

\paragraph{What passes in the control samples} Field peaks avoid known systems but not the search's own entries: \NNullCoinc\ of the held-out field peaks coincide with search entries, which we test in their own right. Of the other \NNullClean, \NNullCleanPass\ pass (\RateNullClean\%; 95\% binomial interval \RateNullCleanLo--\RateNullCleanHi\%; Table~\ref{tab:method}). Because the held-out peaks include locations on the preliminary candidate list, the full held-out sample is not independent of the development of the test. This subset contains no search entries, although we defined it after the validation and have not tested how far its fields are from the candidates and the development peaks. Four of the \NNullTwoPass\ passing peaks coincide with search entries: our candidates Draco~III and Piscis Austrinus~I (Section~\ref{sec:systems}), a field the search flagged for a large galaxy in the Siena Galaxy Atlas \citep{moustakas2023}, and a rejected entry that does not pass at its own size and distance. A fifth lies $6'$ from the open cluster NGC~2204 \citep{hunt2023}. The other \NNullUnexpl\ have no identified counterpart.

Most field peaks are less significant than the candidates, so the closest control is the set of rejected entries, as classified when the validation was defined. We tested them only after the test was fixed. They include \NRejLateB\ grade-B peaks, \NRejLateBTargets\ of them now candidates, that were classed as rejected at that time; none passes, and we exclude them from the significance-matched comparison below. They come from the same search, cover the candidates' range of significance, and use the same aperture rule. The comparison has two limits. The rejected entries were not selected as candidates (Section~\ref{sec:cands}), and at $\BScreenFloor\leq\sqrt{\mathrm{TS}}<7$ fewer of them use the minimum $3'$ aperture (\PctRejMinAp\% against \PctCandMinAp\%). Across all \NRejTwo\ rejected entries, \NRejSmallPass\ of \NRejSmall\ passed at $3'$ and \NRejLargePass\ of \NRejLarge\ at larger apertures. Of their \NRejTwoPass\ passes, \NRejRealPass\ are cataloged clusters or associations or lie in the field of a large galaxy. At $\BScreenFloor\leq\sqrt{\mathrm{TS}}<7$, where \NCandLtSeven\ of the \NCand\ candidates lie, \NRejLtSevenPass\ of \NRejLtSeven\ rejected entries pass, compared with \NCandLtSevenPass\ of the \NCandLtSeven\ candidates. We weight the rejected-entry pass rates by the number of candidates in five bins of significance, with edges at $\sqrt{\mathrm{TS}}=\MatchedBinEdges$. In these bins the rejected entries pass in \MatchedBinRej\ cases, and the bins hold \MatchedBinCand\ candidates. The result is a control benchmark of \ExpMatched\ passes among the \NCand\ candidates (95\% interval \ExpMatchedLo--\ExpMatchedHi\ from the sampling uncertainty of the bin rates). For the interval, each bin with $k$ passes among $n$ entries has a Jeffreys posterior, $\mathrm{Beta}(k+1/2,\,n-k+1/2)$, which gives the bins without a pass a nonzero rate; we sum draws of the bin rates weighted by the number of candidates in each bin. The benchmark is conditional on the pass requirement, which we chose with the preliminary candidates in view, and on the two limits above; it is not an independently calibrated null expectation. We observe \NCandPassAllWord\ passes.

Passes are thus rare in both controls, and most of those among the rejected entries are real populations other than satellites: star clusters, Magellanic associations, and sources around large galaxies. The candidates were selected to resemble stellar systems, so such populations should be more common among them. Two of our eight passes are of this kind, and a third is a group of quasars (Sections~\ref{sec:exgal} and \ref{sec:fp}).

We also tested each random comparison aperture in the control fields against the other 299 in its field. About \RateRandLo--\RateRandHi\% passed, depending on whether one or two of the other apertures could equal or exceed each count (\RateRandSmLo--\RateRandSmHi\% at $3'$ and \RateRandLgLo--\RateRandLgHi\% at larger apertures). At one random position per field, this corresponds to about \ExpRandLo--\ExpRandHi\ passes in \NCand\ fields. The candidates are imaging peaks, not random positions, and for them the control samples, which include some real stellar populations, give \ExpMatched\ (rejected entries) to \NExpFalseClean\ (held-out field peaks that are not search entries) expected passes; the full held-out sample, which includes two of our candidates, gives \NExpFalse. One such pass among our eight would therefore be unsurprising.

\paragraph{Groups and mutual consistency} $N_{\rm grp}$ counts the sources that agree with one source of the group. Two members need not agree with each other, and a source with a large uncertainty agrees with a wide range of motions. The comparison apertures calibrate how rare a group of a given size is, but the count is not by itself the size of a single kinematic population. As a stricter check we found, in each candidate aperture and in its \NRand\ comparison apertures, the largest set of selected sources in which every pair agrees. For Draco~III, Piscis Austrinus~I, Chamaeleon~IV, and Legacy~1, this set has \ClqDraIII, \ClqPsaI, \ClqChaIV, and \ClqLegI\ sources, against comparison medians of \ClqMedDraIII, \ClqMedPsaI, \ClqMedChaIV, and \ClqMedLegI; \ClqGeDraIII, \ClqGePsaI, \ClqGeChaIV, and \ClqGeLegI\ comparison apertures match or exceed it. All four would therefore pass on this count as well, Piscis Austrinus~I at the limit. After the extragalactic screen Piscis Austrinus~I would not: \ClqGeScrPsaI\ comparison apertures match or exceed its set of \ClqScrPsaI. Virgo~IV would not pass either: its largest mutually consistent set has \ClqVirIV\ sources, against a median of \ClqMedVirIV, and \ClqGeVirIV\ comparison apertures match or exceed it. Its group of 48 is defined around a faint source ($G=20.6$) whose proper-motion uncertainty is twice the median of the group, and it joins the stars of the galaxy with a second population that differs in both proper motion and radial velocity (Section~\ref{sec:systems}). The \gaia\ test alone does not isolate the members of Virgo~IV; its confirmation rests on the spectroscopy of the companion Letter. About their weighted mean motion, with the same 10\,\kms\ intrinsic dispersion, the groups of Draco~III and Chamaeleon~IV are consistent with a single motion ($\chi^2=\JChiDraIII$ and \JChiChaIV\ for \JDofDraIII\ and \JDofChaIV\ degrees of freedom). Those of Piscis Austrinus~I (\JChiPsaI\ for \JDofPsaI), Legacy~1 (\JChiLegI\ for \JDofLegI), and Virgo~IV (\JChiVirIV\ for \JDofVirIV) are not, which is one reason Table~\ref{tab:passes} takes its motions from the mutually consistent sets. In Chamaeleon~IV two different sources define groups of eight, and the test keeps the first.

\paragraph{Conventions of the test} The reflex motion $\boldsymbol{\mu}_{\rm reflex}$ in Table~\ref{tab:method} is the proper motion of an object at rest in the Galactocentric frame at the candidate's position and distance $D$, with the Sun 8.122\,kpc from the Galactic center and 20.8\,pc above the plane, moving at $(12.9, 245.6, 7.78)$\,\kms\ \citep[the default frame of][]{astropy2022}. An aperture with no selected source has $N_{\rm grp}=0$.

\paragraph{Motions} Because a group can join two populations, the motions in Table~\ref{tab:passes} are not group medians. Each is the inverse-variance weighted mean of the sources in the largest mutually consistent set before the extragalactic screen, with the same 10\,\kms\ term in each covariance. Its uncertainty is the formal one for a fixed list of sources. It does not include the choice of the sources, which were selected for agreeing with one another, so the true uncertainty is larger; Piscis Austrinus~I, whose motion changes after the screen, shows by how much it can be. For \NTieRows\ of the eight candidates, more than one set has the largest size. These sets differ by a few sources near the limit of the agreement criterion, and we average only the sources common to all of them. Such ties are expected even for a single population: when we redraw the motions of the sources in these sets from one true motion with their measured uncertainties, the largest set is not unique in \TieSimLo--\TieSimHi\% of draws, depending on the candidate. The motion does not enter the pass requirement.

\paragraph{The comparison-aperture draw} A pass can depend on which \NRand\ comparison apertures are drawn. For each passing candidate we drew 20,000 apertures from the same annulus and applied the pass requirement to 20,000 random subsets of \NRand. Chamaeleon~IV passes in \RedrawChaIV\% of these subsets (\RedrawScrChaIV\% after the extragalactic screen): \RedrawGrpFracChaIV\% of the apertures match or exceed its group, or \RedrawGrpExpChaIV\ per \NRand\ against the two allowed. Virgo~IV, Draco~III, Piscis Austrinus~I, and Legacy~1 pass in \RedrawVirIV\%, \RedrawDraIII\%, \RedrawPsaI\%, and \RedrawLegI\%, and the NGC~1395, quasar, and ICA~57 fields in \RedrawNGC\%, \RedrawQSO\%, and \RedrawICA\%. The apertures overlap within one field, so these fractions describe the draw and not independent sky.

\section{What a Failed Test Means}\label{sec:sens}
\begin{figure}
\centering
\includegraphics[width=0.5\textwidth]{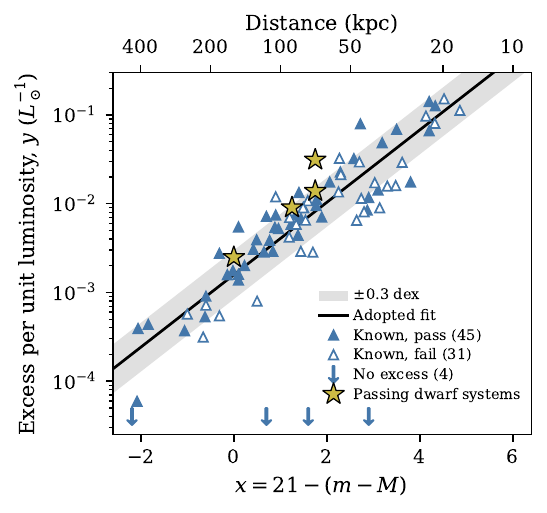}
\caption{The calibration behind the sensitivity estimate. The excess of selected \gaia\ sources per unit luminosity, $y$, falls with distance as a power law for the \NCalElig\ known dwarf galaxies and ultra-faint compact satellites; the line is the adopted fit to the \NCalFit\ with a positive excess and the band is its scatter. Filled triangles pass the test and open triangles fail; arrows mark the systems without a positive excess. Passing and failing systems mix along the line: \CalAbovePass\ of the \CalAboveN\ above it pass, against \CalBelowPass\ of the \CalBelowN\ below it. Stars mark the four dwarf systems that passed, at their search-fit luminosities and distances. Draco~III, Piscis Austrinus~I, and Chamaeleon~IV lie within the scatter.}
\label{fig:calfit}
\end{figure}

\gaia's $G<21$ limit reduces its sensitivity to faint and distant systems. To estimate which candidates the test could detect, we used the \NCalElig\ dwarf galaxies and ultra-faint compact satellites among the \NKnownSys\ known systems of Section~\ref{sec:test}; most of the others are globular clusters, whose crowded cores make their \gaia\ counts unreliable. For the \NCalFit\ with a positive excess of selected \gaia\ sources, we fit the excess per unit luminosity as a power law in distance (scatter \YCalScatter\,dex; Figure~\ref{fig:calfit}). Explicitly, $\log_{10}y=\YCalA+\YCalB\,x$, where $x=21-(m-M)$ and $y=(N_{\rm sel}-\tilde N_{\rm sel})/(f\,L_V/L_\odot)$ is the excess over the comparison-aperture median $\tilde N_{\rm sel}$ per solar luminosity; $f=r_{\rm ap}^2/(r_{\rm ap}^2+r_h^2)$ is the fraction of a Plummer profile inside the aperture and $L_V$ follows from $M_V$ with $M_{V,\odot}=4.83$. The fit is an unweighted least-squares line in $\log_{10}y$.  For each candidate we predict the median excess in $N_\mathrm{sel}$, $f\,(L_V/L_\odot)\,y(x)$, from its DR11 luminosity, inferred from the richness of its imaging fit at the search distance (not the refitted values of Table~\ref{tab:passes}); we call these the search-fit values. We compare this prediction with the excess a Poisson count would need to reach $p<0.01$ above the comparison-aperture median, which we call the local threshold: one more than the 99th percentile of a Poisson distribution with mean $\max(\tilde N_{\rm sel},0.5)$, minus $\tilde N_{\rm sel}$. The estimate uses star counts alone; it omits the scatter and the common-motion requirement.

For Figure~\ref{fig:calib} (right), we solve for the absolute magnitude at which the predicted excess equals each candidate's local threshold. We summarize these limits within 0.15\,dex of each distance along the curve, requiring at least five fields. The band shows variation among fields. It omits scatter in the source yield at fixed luminosity and distance, and the test also requires a co-moving group. Among known systems, \NKnownBrightPass\ of \NKnownBright\ brighter than the median limit pass, compared with 10 of \NKnownFaint\ on the fainter side.

The \NCandFail\ candidates that failed fall into three classes. For \NUnderpowered, the predicted excess is below the local threshold. For \NNearer, the candidate is nearer than the closest calibrator and the model does not apply. For the other \NPowered, the predicted excess is above the local threshold. The ancillary files list the calibration inputs for each known system and the predicted excess and threshold for each candidate.

We checked three assumptions. First, we replaced the Poisson threshold with the empirical count threshold in each field, one more than the third-largest of its \NRand\ comparison counts because ties count against the candidate. This threshold is higher than the Poisson value in \NEmpHigher\ of the \NCand\ fields and lower in \NEmpLower, and it changes the class of three failed candidates. Second, the logarithmic fit excludes \NCalDropped\ calibrators with zero or negative excess. We fitted the source counts directly, once with and once without these systems. Including these systems did not change the classification of any failed candidate. The calibration itself is uncertain: the number of failed candidates predicted below threshold, \NUnderpowered\ in our adopted fit, ranges from \NUnderBootLoTwo\ to \NUnderBootHiTwo\ across bootstrap resamplings of the calibrators (95\% range) and is \NUnderCMall\ in the count-level model.

Third, the calibration divides the excess by the fraction $f$ of a Plummer profile inside the test aperture, but an extended system also places stars in the comparison apertures, which lowers the measured excess. For each calibrator we integrated its profile over a comparison aperture at the median offset. That fraction is at most \CompFracMax\% of $f$ (Sextans), exceeds 5\% of $f$ for \CompFracN\ calibrators, and is at most \CompFracCandMax\% of $f$ for the candidates. Replacing $f$ by $f$ minus that fraction, for calibrators and candidates alike, changes the fitted line by less than 0.01\,dex and does not change the classification of any failed candidate.

The \NDwarfPredBelow\ dwarf systems passed although their predicted excesses fell below their local thresholds. For three of them, the observed excess exceeds the median prediction by 0.20--0.25\,dex, within the calibration scatter. For Virgo~IV, the search-fit luminosity used in the prediction is 1.3\,mag fainter than the refitted value. We did not estimate a count for Legacy~1, whose \DsearchPSeighteightsix\,kpc search distance is nearer than the closest calibrator at \DCalMin\,kpc. The satellite calibration does not apply to the three contaminants.

\paragraph{Probability of meeting the count requirement} To estimate the probability of meeting the count requirement, we held the fitted luminosity--distance relation fixed and fitted the counts of all \NCalElig\ calibrators, including nondetections. Allowing for Poisson fluctuations in the satellite counts and drawing backgrounds from the comparison apertures gives a residual scatter of 0.19\,dex in the mean satellite signal. At the search-fit luminosities, the median probability of meeting the empirical count requirement is \PdMedian\% for the \NUnderpowered\ below-threshold failures and the range is \PdAboveLo--\PdAboveHi\% for the \NPowered\ above threshold. The probabilities are \PdDwarfLo--\PdDwarfHi\% for the three dwarf-galaxy candidates that passed and \PdVirIV\% for Virgo~IV, rising to \PdVirIVBest\% with its refitted luminosity. The model predicts \PdCalExp\ count passes among the calibrators, compared with \PdCalObs\ observed.

\paragraph{The candidates collectively} Of the 128 candidates predicted below threshold, eight meet the count requirement. Seven of the 70 beyond 30\,kpc meet both requirements, including the three astrophysical contaminants. Only one of the 58 nearer candidates meets the count requirement, and it fails the group test. We refitted each candidate using the composite and six single isochrones, three kernel sizes, and a free distance, adopting the highest-TS fit. If all were satellites, the calibration above predicts $22.7\pm4.0$ would meet the count requirement, excluding calibration uncertainty. However, near the detection threshold, fluctuations in stellar counts affect both detection and inferred luminosity. We therefore repeated the imaging fits and \gaia\ measurements at the recovered peaks of the 80 calibrators, fitting the source counts directly, including nondetections. For the 21 systems beyond 30\,kpc with search $\sqrt{\mathrm{TS}}<10$, the median signal is 0.74 times the original prediction, or 0.57 when restricted to the 16 also predicted below threshold. These calibrations predict 10.5 and 8.6 count passes among the 70 distant candidates, consistent with the seven observed.

The 63 distant candidates that failed the count test contain 436 selected sources, compared with 430 expected from the local comparison apertures and 513--529 if all were satellites, conditional on failing the count test. However, selecting imaging peaks can itself produce a \gaia\ excess. We therefore weighted rejected search entries that failed the count test to match the candidates in imaging significance, distance, aperture size, and local source density. We reweighted each field count distribution by $\exp(\beta z)$, where $z$ is the count standardized by the mean and standard deviation of the comparison apertures. The matched controls give $\beta=0.18\pm0.06$, which we apply only to the field component, propagating its uncertainty. This raises the field expectation to 454 sources. We fitted a mixture of the field and satellite count distributions, each normalized over counts at or below the third-largest comparison count. With a uniform prior on the satellite fraction and marginalizing over calibration and background uncertainties, we obtain $0.15^{+0.17}_{-0.11}$ and $0.19^{+0.23}_{-0.14}$ for the two calibrations (68\% credible intervals). Under both calibrations, the posterior probability that fewer than half are satellites is approximately 90\% or greater, although a purely field population fits nearly as well as the best-fitting mixture. The calibration is least certain near the detection threshold, where 51 of the 70 candidates but only three of the 21 calibrators have $\sqrt{\mathrm{TS}}<6$.

Of the 23 known systems within 30\,kpc, 17 pass the test, including all 12 NGC globular clusters. Among the remaining 11, Ursa Major~III, Draco~II, Segue~1, Tucana~III, and Hydrus~I pass. We do not quote a limit on the satellite fraction for the \NNear\ below-threshold candidates within 30\,kpc. At these distances, stars contributing to an imaging overdensity are often bright enough to appear in \gaia. In units of the local comparison-count scatter, the mean excess is $\ZNearCand\pm\ZNearCandErr$ for the candidates, $\ZNearField\pm\ZNearFieldErr$ for field peaks, and $\ZNearRej\pm\ZNearRejErr$ for rejected entries. Although the candidates show a larger excess, neither control is matched to them in imaging significance or crowding.

For the \NUnderpowered\ candidates predicted below the local threshold, a single failure is weak evidence about whether the candidate is a satellite. For the \NNearer\ nearer than the closest calibrator, the model does not apply. Of the \NPowered\ predicted above the local threshold, two are UNIONS~2 and UNIONS~3 \citep{smith2026}; adopting their published distances and fainter luminosities puts both predicted excesses below their local thresholds. Of the remaining \NPoweredOther, \NPoweredNoExcess\ show no excess. For each of the other three, the observed excess is at most one-third of the prediction. That disfavors satellites as luminous as their search fits imply, but those luminosities can be wrong by more than a magnitude. A failed test therefore does not reject an individual candidate in any of the three classes.

\section{Comparison with \gaia\ DR3 and Inflated Uncertainties}\label{sec:dr3}
We repeated the same test on \gaia\ DR3 \citep{gaiadr3}, with the same cuts, except that DR3 has no flag for unreliable astrometry. The chance-pass rates in the two releases are therefore not matched. All \NCandPassDRthreeLower\ candidates that pass in DR3 also pass in DR4: Virgo~IV, Draco~III, Legacy~1, LSDR11 J2303+2211, and ICA~57. DR4 adds Piscis Austrinus~I, Chamaeleon~IV, and the NGC~1395 field. Among the \NKnownSys\ known systems, \NKnownSysPassDRthree\ pass in DR3 and \NKnownSysPass\ in DR4. For 27.9 million sources matched within $0.2''$ and passing common quality cuts in both releases, we compared the median proper-motion uncertainty per coordinate in 0.25\,mag bins of DR3 $G$. The median DR3-to-DR4 ratio across bins at $15\leq G<19$ is 2.7, rising to 3.2 at $G\simeq20.9$. In both Piscis Austrinus~I and Chamaeleon~IV, all but one of the selected sources are fainter than $G=19.4$, with medians of $G=\GmedNewLo$ and \GmedNewHi, where the gain in precision approaches a factor of three.

\gaia\ DR4 astrometric uncertainties are underestimated by factors of 1.03 to 1.3 \citep{gaiadr4summary,fabricius2026}. With every parallax and proper-motion uncertainty multiplied by 1.3 in both the candidate's and the comparison apertures, seven of the eight candidates still pass; the quasar group does not.

\bibliographystyle{aasjournalv7.1}
\bibliography{ms}

\end{document}